\documentclass{aa}  

\usepackage{array}
\usepackage{tabularx}
\usepackage{siunitx}
\usepackage{graphicx}
\usepackage{txfonts}
\usepackage{lipsum}
\usepackage{subcaption} 
\usepackage[version=4]{mhchem}
\usepackage{placeins}
\usepackage{hyperref}
\usepackage{soul}
\hypersetup{
    colorlinks=true,
    linkcolor=blue,
    citecolor=blue,
    urlcolor=blue
}

\usepackage{lscape}             
\usepackage{placeins}           

\begin{document}


\titlerunning{Deuterated formaldehyde in interstellar ices}
\authorrunning{Quitián-Lara et al.}

   \title{Deuterated formaldehyde in interstellar ice analogues: Laboratory infrared spectra in \ce{H2O}-, CO-, and \ce{CO2}-rich environments}


%
%
%

  \author{Heidy M. Quitián-Lara\inst{}\thanks{Corresponding author: heidyql@mpe.mpg.de}
\and Adam Vyjidak\inst{}
\and Barbara Michela Giuliano\inst{}
\and Paola Caselli\inst{}}
   
   \institute{Max-Planck-Institut für extraterrestrische Physik,
              Gießenbachstraße 1, D-85748 Garching, Germany }

   \date{\today}

 
  \abstract
{Formaldehyde (\ce{H2CO}) is an important intermediate in interstellar ice chemistry, and its deuterated isotopologues can provide information on the chemical history of cold molecular material. However, the infrared signatures of deuterated formaldehyde in mixed ices remain poorly characterised. We present Fourier-transform infrared (FTIR) spectra of pure \ce{H2CO} and \ce{D2CO} ices and of binary and ternary mixtures containing \ce{H2O}, CO, and \ce{CO2}, including premixed and layered samples. 
Our results show that the \ce{D2CO} C=O stretching band shifts towards lower wavenumbers in premixed \ce{H2O}:\ce{D2CO} ice ($-4$ cm$^{-1}$) and towards higher wavenumbers in premixed \ce{CO}:\ce{D2CO} ice ($+7$ cm$^{-1}$), relative to pure \ce{D2CO} ice. The asymmetric and symmetric \ce{CD2} stretching bands shift towards higher wavenumbers in the \ce{H2O}-rich matrix ($+9$ and $+8$ cm$^{-1}$, respectively) and towards lower wavenumbers in the CO-containing matrix ($-7$ and $-3$ cm$^{-1}$, respectively). During annealing, several \ce{D2CO} bands become narrower, and some develop more distinct structure, consistent with a phase transition. The deposition method also affects the visibility of \ce{D2CO} at elevated temperatures. In both \ce{CO}:\ce{D2CO} and \ce{CO}:\ce{CO2}:\ce{D2CO} ices, its bands are identifiable at higher temperatures in the premixed samples than in the corresponding layered samples. These results show that interpreting astronomical spectra of deuterated formaldehyde requires laboratory references for mixed ices, because pure-ice band positions alone do not capture the effects of the surrounding matrix. The spectra presented here provide a laboratory database for interpreting \ce{D2CO} signatures in mixed interstellar ices.}


   \maketitle
       \nolinenumbers

\section{Introduction}

Formaldehyde (\ce{H2CO}) is one of the simplest oxygen-bearing organic molecules identified in the interstellar medium (ISM) \citep{Snyder1969} and has been widely detected in cold molecular clouds and protostellar environments \citep{Maret2004,Mahmut2024,QuitianLara2024,Imanaly2026}. In cold, dense regions, it forms efficiently on dust-grain surfaces through the successive hydrogenation of CO during freeze-out \citep{Watanabe2002,Fuchs2009,Cuppen2009}. Formaldehyde also links simple interstellar species to complex organic molecules (COMs) \citep{Herbst2009}. Grain-surface chemistry during the cold stages of star formation provides pathways towards increasing molecular complexity, with \ce{H2CO} and \ce{CH3OH} acting as important intermediates in the chemical evolution of CO-rich ices \citep{CaselliCeccarelli2012,Linnartz2015}. Non-energetic H-atom addition and abstraction reactions within the \ce{CO}--\ce{H2CO}--\ce{CH3OH} network can generate reactive radicals and promote the formation of more complex organic species under cold prestellar conditions \citep{Fedoseev2015,Chuang2016}.

The chemical composition of interstellar ices also provides a record of the conditions under which they formed. Ice mantles are expected to develop a stratified composition, with CO-rich material accumulating over the predominantly \ce{H2O}-rich layers formed earlier \citep{Watanabe2002,Fuchs2009,Cuppen2009,Boogert2015,Cuppen2024}. This accumulation is particularly active in the dense cores of molecular clouds due to catastrophic CO freeze-out \citep{Caselli1999}. The abundance and local molecular environment of solid \ce{H2CO} can therefore serve as indicators of the physical and chemical conditions associated with CO freeze-out and subsequent hydrogenation \citep{Fuchs2009,Cuppen2009,Boogert2015}. As icy mantles are incorporated into later stages of star and planet formation, their molecular content may contribute to the material inherited by protostellar and planetary systems \citep{CaselliCeccarelli2012,Linnartz2015}.

Formaldehyde can also preserve isotopic signatures established during the cold stages of star formation \citep{Parise2006,Chahine2024}. Low-temperature experiments have shown that deuterated formaldehyde can form within the same grain-surface reaction network, through D-atom addition and H--D substitution reactions involving CO and \ce{H2CO} \citep{Hidaka2007,Hidaka2009}. The resulting deuteration is sensitive to the physical and chemical conditions in which the ice forms. Measuring isotopologue abundances can therefore provide complementary information about the material's history.

Millimetre observations have found high deuteration of formaldehyde in prestellar cores and low-mass protostars, consistent with HDCO and \ce{D2CO} retaining a record of the cold prestellar phase before release from icy grain mantles \citep{Bacmann2003,Parise2006,Chahine2024}. The detection of both HDCO and \ce{D2CO} in a young planet-forming system extends this connection to later stages of planetary-system formation \citep{Podio2024}. Rotational-line emission from gas-phase \ce{H2CO} has been used as a tracer of streamers, elongated flows that channel material from protostellar envelopes onto disks. For example, \ce{H2CO} and \ce{C^{18}O} emission trace the $\sim$3000~au streamer feeding Per-emb-50 \citep{ValdiviaMena2022}. In IRS~63, \ce{H2CO} traces both the disk and a large-scale streamer; \ce{HDCO} is detected in both structures, whereas \ce{D2CO} is concentrated on the disk side impacted by the streamer and is also detected at two positions along the outflow \citep{Podio2024}. These detections show how observations of formaldehyde isotopologues can trace the distribution of deuterated material in accretion flows and their interaction with the disk. Observations with the James Webb Space Telescope (JWST) have expanded the molecular inventory accessible in interstellar ices, enabling the characterisation of major ice constituents and the identification of functional groups in COMs \citep{McClure2023}. JWST has also detected solid isotopologues, including HDO toward HOPS~370 and IRAS~20126+4104 \citep{Slavicinska2024} and L1527~IRS \citep{Slavicinska2025}, as well as \ce{^{13}CO} and \ce{^{13}CO2} along two dense prestellar sightlines in the Chamaeleon~I molecular cloud \citep{McClure2023}. Astrochemical models predict substantial deuterium fractionation of \ce{H2CO} \citep{Cazaux2011} and \ce{CH3OH} \citep{Riedel2023,Riedel2025} in prestellar core ices, suggesting that their deuterated isotopologues could be promising targets for JWST observations.

Interpreting these observations requires laboratory reference spectra that account for the ice matrix. Laboratory experiments show that the surrounding matrix can alter band positions, widths, profiles, and strengths. For example, the profile and peak position of CO in \ce{H2O} ice depend on the structure of the water matrix and on how the ice is prepared \citep{Palumbo1997}; mixing \ce{H2O} and CO also changes the profiles and strengths of their vibrational bands \citep{Bouwman2007}. Comparisons of premixed and layered ice analogues have likewise shown that the way the components are deposited can produce distinguishable signatures in molecular band positions and profiles \citep{Mueller2021}. Recent measurements of optical constants and band strengths for mixed \ce{H2O}--\ce{CO2}--CO ices further highlight the need for laboratory data that represent the composition of the ice being modelled \citep{Mate2025}. These effects are especially relevant to isotopologue identification, since matrix-induced shifts and profile changes can influence whether an observed feature is diagnostic of isotopic substitution.

Despite the growing number of astronomical detections, relatively few isotopologues have been identified in interstellar ices. Their identification is constrained in part by the limited availability of laboratory reference spectra and spectral databases for these species. Systematic broadband measurements of methanol and its deuterated isotopologues in pure, \ce{H2O}-rich, and CO-rich ice environments show how controlled experiments can provide diagnostic infrared fingerprints for astronomical applications \citep{Vyjidak2026}. Spectral repositories such as the Leiden Ice Database for Astrochemistry (LIDA)\footnote{\url{https://icedb.strw.leidenuniv.nl}} compile laboratory spectra of pure and mixed ice analogues across a range of temperatures and chemical environments \citep{Rocha2022}. For formaldehyde, recent work has reported direct infrared measurements of low-temperature \ce{D2CO} ice \citep{Santos2022}, whereas other spectroscopic studies have focused largely on gas-phase rotational and high-resolution rovibrational measurements \citep{Bocquet1999,Perrin1998,Lohilahti2001,Lohilahti2006,Zakharenko2015}. Solid-phase studies have also considered \ce{D2CO} as a reactant or reaction product in low-temperature chemical processes \citep{Hidaka2009,Minissale2015}. A systematic characterisation of its infrared bands across astrophysically relevant ice matrices and deposition geometries is therefore still needed.

In this work, we present a systematic laboratory infrared study of \ce{D2CO} in pure, binary, and ternary ice analogues containing \ce{H2O}, CO, and \ce{CO2}. These measurements extend the laboratory spectral coverage of deuterated formaldehyde in astrophysically relevant mixed-ice environments and complement existing astrochemical ice databases.

The experimental setup and ice-deposition procedures are described in \hyperref[sec:methods]{Section~\ref*{sec:methods}}. Both premixed and layered configurations are considered in \hyperref[sec:results]{Section~\ref*{sec:results}}. The FTIR spectra of pure ices are presented in \hyperref[sec:pure_ices]{Section~\ref*{sec:pure_ices}}, followed by the analysis of binary and ternary mixtures in \hyperref[sec:matrix_effects]{Section~\ref*{sec:matrix_effects}} and \hyperref[sec:ternary_ices-dep-method]{Section~\ref*{sec:ternary_ices-dep-method}}, respectively. The thermal evolution of the samples is examined in \hyperref[sec:annealing]{Section~\ref*{sec:annealing}}. The astrophysical implications for interstellar ices and JWST observations are discussed in \hyperref[sec:discussion]{Section~\ref*{sec:discussion}}, and the main conclusions are summarised in \hyperref[sec:conclusions]{Section~\ref*{sec:conclusions}}.


\section{Experimental methods}
\label{sec:methods}

\subsection{Experimental setup}
\label{sec:experimental_setup}

\begin{figure}[htbp]
    \centering
    \includegraphics[width=\columnwidth]{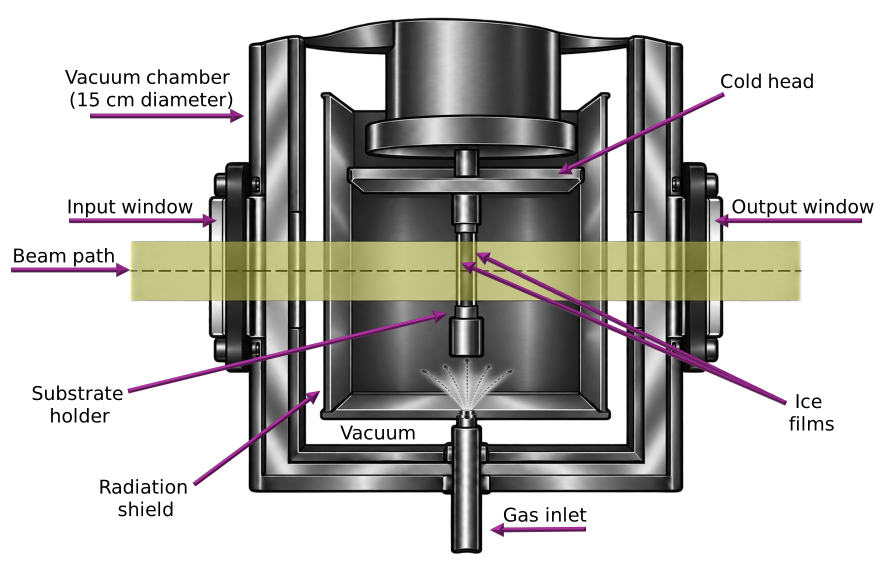}
    \caption{ Schematic of the cryostat setup used for ice deposition, coupled to the FTIR spectrometer at the CASICE laboratory. Adapted from \citet{Vyjidak2026}.
    }
    \label{fig:chamber}
\end{figure}

The experiments were performed at the CASICE laboratory of the Center for Astrochemical Studies (CAS), Max Planck Institute for Extraterrestrial Physics (MPE), using a closed-cycle helium cryostat coupled to a Bruker VERTEX 70v Fourier-transform infrared (FTIR) spectrometer. Fig.~\ref{fig:chamber} shows a schematic of the cryostat and its main components. Infrared spectra were recorded in transmission geometry using a deuterated triglycine sulphate (DTGS) detector and were subsequently analysed in absorbance units. Sample spectra were acquired over a spectral range of 6000--30~cm$^{-1}$, with a spectral resolution of 1~cm$^{-1}$. All measurements, including sample and background spectra, were acquired using 64 co-added scans. Baseline correction was subsequently performed in OMNIC using first-order polynomial fits over selected spectral intervals to minimise baseline variations while preserving the molecular absorption features. Further details of the experimental setup are provided by \citet{Vyjidak2026}.

The ice samples were deposited onto a high-resistivity float-zone silicon (HRFZ-Si) substrate mounted on the cold head of the cryostat and cooled to 10~K. Optical windows made of the same HRFZ-Si material, purchased from Tydex, were used in the vacuum chamber. The substrate temperature was monitored using a silicon diode sensor connected to a Lake Shore Model 335 temperature controller.
The vacuum chamber is equipped with a gas-injection port located approximately \SI{7}{\centi\metre} from the substrate. The gas inlet was not directed towards the substrate, allowing background deposition of the gas-phase species onto both sides of the cold silicon substrate. The vacuum system consists of a turbomolecular pump with a nitrogen pumping speed of \SI{85}{\liter\per\second}, backed by a rotary pump with a pumping capacity of \SI{5}{\cubic\metre\per\hour}. Upon cooling the substrate to 10~K, a base pressure of approximately \SI{1e-7}{\milli\bar} was typically achieved. Before ice deposition, background spectra were recorded at room temperature and 10~K, the latter being used as a reference for subsequent FTIR measurements. Comparison of the spectra before and after deposition suggests that residual water is introduced mainly with the samples. Based on the integrated absorbance of the O--H stretching band, the contribution of residual water is estimated to be of the order of 1\% or less relative to the deposited species in molecular abundance under our experimental conditions.

\subsection{Ice preparation}
\label{sec:ice_preparation}

\begin{table}[t!]
\caption{Summary of the ice experiments}
\label{tab:experiments}
\centering
\small
\setlength{\tabcolsep}{3pt}
\renewcommand{\arraystretch}{1.1}
\begin{tabular}{@{}llccl@{}}
\hline\hline
Sample & Preparation & Ratio &
Spectra recorded at (K) \\
\hline
\ce{H2CO} & pure &  & 10, 30, 60, 80, 110 \\
\ce{D2CO} & pure &  & 10, 30, 60, 80, 110 \\
\hline
\ce{CO}:\ce{H2CO} & premixed & 1:1 & 10, 30, 70, 90, 110 \\
\ce{H2O}:\ce{D2CO} & layered & 2:1 & 10, 30, 60, 80, 110 \\
\ce{H2O}:\ce{D2CO} & premixed & 2:1 & 10, 30, 60, 80, 110 \\
\ce{CO}:\ce{D2CO} & premixed & 1:1 & 10, 30, 60, 80, 110 \\
\ce{D2CO}:\ce{CO} & layered & 1:1 & 10, 30, 60, 80, 110 \\
\hline
\ce{CO}:\ce{H2O}:\ce{D2CO} & premixed & 1:2:1 & 10, 30, 60, 80, 110 \\
\ce{CO2}:\ce{CO}:\ce{D2CO} & layered & 1:1:1 & 10, 30, 60, 80, 110  \\
\ce{CO}:\ce{CO2}:\ce{D2CO} & premixed & 1:1:1 & 10, 30, 60, 80, 110 \\
\ce{CO2}:\ce{D2CO}:\ce{H2O} & layered & 1:1:2 & 10, 30, 60, 80, 110  \\
\ce{CO2}:\ce{H2O}:\ce{D2CO} & premixed & 1:2:1 & 10, 30, 60, 80, 110  \\
\hline
\end{tabular}

\tablefoot{All ice samples were deposited at 10~K. Components are listed in preparation order for both premixed and layered ices. The ratios follow the same order and denote nominal gas-phase proportions at a total dosing pressure of approximately 5~mbar. The FTIR data files are listed in Appendix~\ref{app:ftir_data}.}

\end{table}

\begin{table*}[!t]
\caption{Infrared bands and parameters adopted for the estimation of the pure-ice thicknesses.}
\label{tab:ice_thickness}
\centering
\small
\setlength{\tabcolsep}{3.5pt}
\begin{tabular}{l c l c c c c c}
\hline\hline
Species &
Band &
Assignment &
\shortstack{Integration\\interval} &
\shortstack{Integrated\\area} &
\shortstack{Band strength,\\$A$} &
\shortstack{Density,\\$\rho$} &
Thickness \\
&
&
&
(cm$^{-1}$) & (cm$^{-1}$) & (cm molecule$^{-1}$) & (g cm$^{-3}$) & ($\mu$m) \\
\hline

\ce{H2CO} & $\nu_2$ & C=O stretch & 1815.89--1658.71 & 5.03 & $1.63\times10^{-17}$\textsuperscript{a} & 0.81\textsuperscript{e} & 0.44 \\

\ce{D2CO} & $\nu_2$ & C=O stretch & 1755.63--1590.72 & 10.23 & $2.80\times10^{-17}$\textsuperscript{b} & 0.81\textsuperscript{e,$\dagger$} & 0.55 \\

CO & $\nu_1$ & C$\equiv$O stretch & 2175.61--2110.03 & 3.64 & $8.70\times10^{-18}$\textsuperscript{c} & 0.80\textsuperscript{e} & 0.56 \\

\ce{CO2} & $\nu_3$ & C=O stretch$^*$ & 2399.34--2298.08 & 5.64 & $1.18\times10^{-16}$\textsuperscript{d} & 1.11\textsuperscript{e} & 0.07 \\

\ce{H2O} & $\nu$(O--H) & O--H stretch & 3811.17--2986.15 & 80.41 & $1.50\times10^{-16}$\textsuperscript{e} & 0.87\textsuperscript{e} & 0.42 \\

\hline
\end{tabular}

\tablefoot{
\textsuperscript{a}\citet{Hudson2024};
\textsuperscript{b}\citet{Santos2022};
\textsuperscript{c}\citet{GonzalezDiaz2022};
\textsuperscript{d}\citet{GerakinesHudson2015};
\textsuperscript{e}\citet{Bouilloud2015}.
\textsuperscript{$\dagger$} No experimental density is currently available for amorphous \ce{D2CO} ice at low temperature; therefore, the density measured for amorphous \ce{H2CO} was adopted as an approximation. \textsuperscript{*} Asymmetric C=O stretching mode.
}
\end{table*}

\begin{figure}[htbp]
    \centering
    \includegraphics[width=0.9\columnwidth]{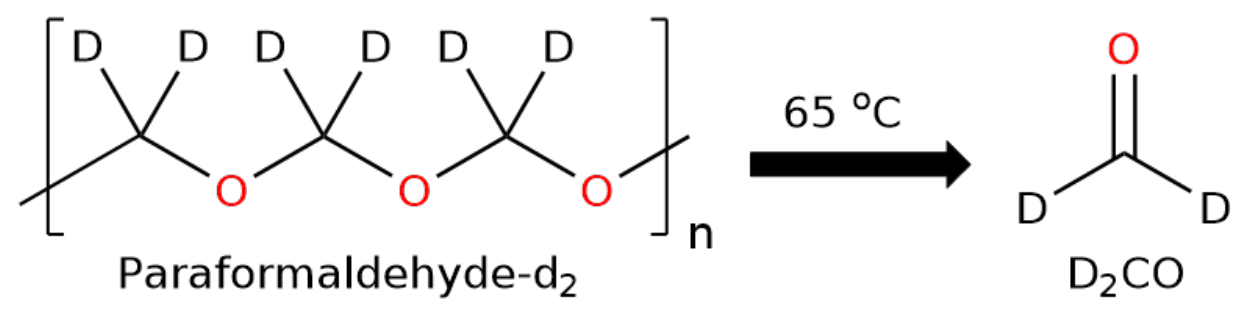}
    \caption{ Schematic representation of the thermal release of gaseous \ce{D2CO} from paraformaldehyde-$d_2$ at 65~$^\circ$C.}
    \label{fig:D2CO_preparation}
\end{figure}

\ce{H2CO} and \ce{D2CO} vapours were generated from paraformaldehyde (95\%, Sigma-Aldrich, product 158127) and paraformaldehyde-$d_2$ (98\% D, Sigma-Aldrich, product 394513), respectively. Custom hermetically sealed copper sample holders were designed for each precursor to prevent cross-contamination between the hydrogenated and deuterated samples. Prior to each experiment, the gas line connecting the sample holder to the deposition system was evacuated to approximately $10^{-6}$~mbar. Each precursor was then heated to 65~$^\circ$C on a dry plate (see Fig.~\ref{fig:D2CO_preparation}). The resulting vapour was collected in a cylinder, allowing the deposition pressure to be controlled before introduction into the experimental chamber.

Pure \ce{H2CO} and \ce{D2CO} ices, as well as binary and ternary mixtures containing \ce{H2O}, CO, and \ce{CO2}, were prepared and deposited onto the silicon substrate at 10~K. The \ce{H2CO} spectra were used as a reference to assess the spectral changes associated with deuteration, while \ce{D2CO} constitutes the main focus of this study. The mixed \ce{D2CO} ices were investigated in both premixed and layered arrangements. These experimental approaches were designed to assess how the surrounding molecular environment and ice structure affect the diagnostic infrared signatures of deuterated formaldehyde.

In all experiments, the pressure in the dosing cylinder was adjusted to approximately 5~mbar to better control the deposition process and gas flow into the vacuum chamber.
 For mixtures containing CO, \ce{CO2}, and formaldehyde, a mixing ratio of 1:1 was used between these components. In mixtures containing \ce{H2O}, the ratio was 2:1 between \ce{H2O} and each of the other components. Premixed ices were deposited in a single step, whereas layered ices were deposited sequentially. Each deposition lasted 10~s for pure and premixed samples, whereas layered samples required successive 10~s deposition steps, one for each layer. Thus, a three-layer ice required three successive deposition steps. Table~\ref{tab:experiments} summarises the samples and experimental conditions used in this study.

The ice thicknesses were estimated from the integrated absorbance of selected infrared bands following the procedure described by \citet{Bouilloud2015}. The molecular column density, $N$, was calculated according to:

\begin{equation}
N = \frac{\ln(10)}{A}\int \mathrm{Abs}(\tilde{\nu})\,d\tilde{\nu},
\end{equation}
\noindent
where $A$ is the corresponding infrared band strength in cm molecule$^{-1}$ and the integrated absorbance is expressed in cm$^{-1}$. The resulting column densities were then converted into ice thicknesses using:

\begin{equation}
d = \frac{N M}{\rho N_{\mathrm{A}}},
\end{equation}
\noindent
where $M$ is the molar mass, $\rho$ is the adopted ice density, and $N_{\mathrm{A}}$ is Avogadro constant. Low-temperature ice densities appropriate for the experimental conditions were adopted for the calculations. The band strengths and densities used for each molecular species, together with their corresponding references, are listed in Table~\ref{tab:ice_thickness}.\\ 

The thicknesses listed in Table~\ref{tab:ice_thickness} were derived from separately deposited pure ices and provide an indication of the component contributions in the mixed samples. The depositions were performed under comparable conditions, with the total pressure in the dosing cylinder adjusted to approximately 5~mbar and the prescribed gas-phase mixing ratios used for each mixture. The total thickness of a mixed ice was estimated by summing the contributions of its components, taking these nominal ratios or the successive layers into account. These values are estimates and do not constitute direct measurements of the solid-phase abundances.


\section{Results}
\label{sec:results}

For clarity, all spectra shown in the figures are individually normalised and vertically offset. We therefore do not compare absolute absorbance values in the following discussion. The corresponding non-normalised spectra are available as electronic material; their file names are listed in Appendix~\ref{app:ftir_data}.

\subsection{Pure \ce{H2CO} and \ce{D2CO} ices at 10 K}
\label{sec:pure_ices}

\begin{figure}[htbp]
    \centering
    \includegraphics[width=\columnwidth]{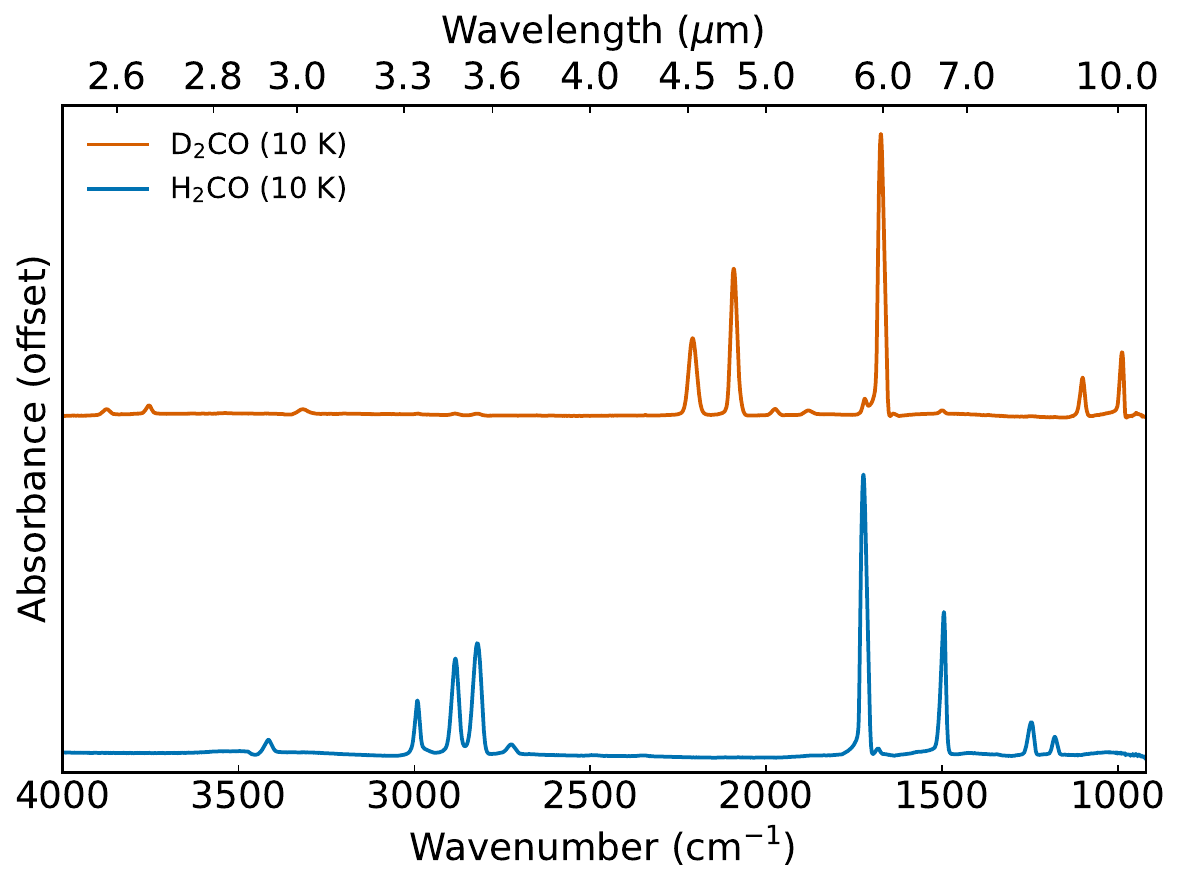}
    \caption{FTIR spectra of pure \ce{H2CO} (bottom) and \ce{D2CO} (upper) ices recorded at 10~K. The corresponding non-normalised spectra are available as electronic material; their file names are listed in Tables~\ref{tab:app_H2CO} and \ref{tab:app_D2CO} of Appendix~\ref{app:ftir_data}.}
     \label{fig:pure_H2CO_D2CO}
\end{figure}

Figure~\ref{fig:pure_H2CO_D2CO} compares the FTIR spectra of pure \ce{H2CO} and \ce{D2CO} ices deposited at 10~K. The principal bands are well defined and separated in both spectra. In the \ce{D2CO} spectrum (upper spectrum of Fig.~\ref{fig:pure_H2CO_D2CO}), the 2209 and 2092~cm$^{-1}$ features correspond to the asymmetric ($\nu_5$) and symmetric ($\nu_1$) CD$_2$ stretching bands, respectively. Their positions can be compared with gas-phase values of 2163 and 2061~cm$^{-1}$ \citep{Lohilahti2006}. The bands at 1973 and 1880~cm$^{-1}$ are consistent with the $2\nu_6$ overtone of the CD$_2$ rocking mode and the $2\nu_4$ overtone of the CD$_2$ wagging mode, respectively \citep{Lohilahti2006,Hoyes1966}. The 1674~cm$^{-1}$ band is assigned to the $\nu_2$ C=O stretch. It is lower by 4~cm$^{-1}$ than the \ce{D2CO} band at 1678~cm$^{-1}$ reported by \citet{Maity2014}, and is close to the 1679~cm$^{-1}$ band measured in low-temperature \ce{D2CO} ice \citep{Santos2022}. The weak feature at 1638~cm$^{-1}$ is consistent with the $\nu_2$ C=O band of \ce{^{13}CD2O}, reported at 1655~cm$^{-1}$ \citep{Maity2014}. The features at 1100 and 988~cm$^{-1}$ are assigned to the $\nu_3$ CD$_2$ scissoring mode and the $\nu_6$ CD$_2$ rocking mode, respectively \citep{Lohilahti2006, Santos2022}.

\begin{table}[t]
\centering
\footnotesize
\setlength{\tabcolsep}{2pt}
\renewcommand{\arraystretch}{1.03}
\caption{Observed bands in pure \ce{H2CO} and \ce{D2CO} ices deposited at 10~K}
\label{tab:pure_H2CO_D2CO_bands}
\begin{tabular}{@{}
  p{0.13\columnwidth}
  p{0.35\columnwidth}
  p{0.46\columnwidth}
@{}}
\hline
Observed\\(cm$^{-1}$) & Assignment & Literature position (cm$^{-1}$) \\
\hline
\multicolumn{3}{@{}l}{\ce{H2CO}} \\
\hline
2992 & $\nu_2+\nu_6$ & 2991$^{a,b}$; 2997$^{c}$ \\
2883 & $\nu_5$ CH$_2$ stretch & 2883--2884$^{a,b}$; 2891$^{c}$ \\
2821 & $\nu_1$ CH$_2$ stretch & 2821--2822$^{a,b}$; 2829$^{c}$ \\
2725 & $\delta$CH$_2+\rho$CH$_2$ & 2724$^{d}$ \\
1723 & $\nu_2$ C=O stretch & 1723--1724$^{a,b}$; 1725$^{c}$ \\
1682 & $\nu_2$ $^{13}$C=O & 1687--1692$^{h}$ \\
1495 & $\nu_3$ CH$_2$ bend & 1494--1495$^{a,b}$; 1500$^{c}$ \\
1246 & $\nu_6$ CH$_2$ rock & 1244--1246$^{a,b}$; 1247$^{c}$ \\
1179 & $\nu_4$ CH$_2$ wag & 1177--1179$^{a,b,c}$ \\
\hline
\multicolumn{3}{@{}l}{\ce{D2CO}} \\
\hline
2209 & CD$_2$ stretch & 2163$^{e}$ \\
2092 & CD$_2$ stretch & 2061$^{e}$ \\
1973 & $2\nu_6$ overtone & 1974--1975$^{e,f}$ \\
1880 & $2\nu_4$ overtone & 1868--1875$^{e,f}$ \\
1674 & $\nu_2$ C=O stretch & 1679$^{g}$ \\
1638 & $^{13}$C=O & 1655$^{h}$ \\
1100 & $\nu_3$ CD$_2$ bend & 1101$^{g}$ \\
988 & $\nu_6$ CD$_2$ rock & 988--989$^{e,g}$ \\
\hline
\end{tabular}

\tablefoot{$^{a}$ \citep{Schutte1993};
$^{b}$ \citep{Hudson2024};
$^{c}$ \citep{Bouilloud2015};
$^{d}$ \citep{Layssac2020};
$^{e}$ \citep{Lohilahti2006};
$^{f}$ \citep{Hoyes1966};
$^{g}$ \citep{Santos2022};
$^{h}$ \citep{Maity2014}.}
\end{table}
In the \ce{H2CO} spectrum (bottom spectrum of Fig.~\ref{fig:pure_H2CO_D2CO}), the 2992~cm$^{-1}$ band is assigned to the $\nu_2+\nu_6$ combination, involving simultaneous excitation of the C=O stretching mode ($\nu_2$) and the CH$_2$ rocking mode ($\nu_6$). The bands at 2883 and 2821~cm$^{-1}$ correspond to the asymmetric ($\nu_5$) and symmetric ($\nu_1$) CH$_2$ stretching modes, respectively \citep{Schutte1993,Bouilloud2015,Hudson2024}. The other principal bands are assigned to the $\nu_2$ C=O stretch at 1723~cm$^{-1}$, the $\nu_3$ CH$_2$ scissoring mode at 1495~cm$^{-1}$, the $\nu_6$ CH$_2$ rocking mode at 1246~cm$^{-1}$, and the $\nu_4$ out-of-plane CH$_2$ wagging mode at 1179~cm$^{-1}$. These assignments agree with low-temperature ice measurements \citep{Schutte1993,Hudson2024}. The 2725~cm$^{-1}$ feature has also been reported for \ce{H2CO} in an \ce{H2O}-rich ice and assigned to a combination of the CH$_2$ bending and rocking modes \citep{Layssac2020}. The weak feature at 1682~cm$^{-1}$ is consistent with the $\nu_2$ C=O band of \ce{^{13}CH2O}, reported at 1687--1692~cm$^{-1}$ \citep{Maity2014}.

We exclude some weak features in Fig.~\ref{fig:pure_H2CO_D2CO} from Table~\ref{tab:pure_H2CO_D2CO_bands} because they likely arise from residual species or contributions from the silicon substrate. The signatures at 3415~cm$^{-1}$ in the \ce{H2CO} spectrum and 3317~cm$^{-1}$ in the \ce{D2CO} spectrum fall within the O--H stretching region of water ice \citep{Bouilloud2015,Bouwman2007,Layssac2020}, suggesting contributions from residual water. In the pure \ce{D2CO} spectrum, two additional weak features are observed at 3755 and 3873~cm$^{-1}$, which could be attributed to vibrational modes of surface silanol (Si--OH) groups. These groups may naturally occur on silicon surfaces through the spontaneous formation and subsequent hydroxylation of a thin native oxide layer upon exposure to ambient air \citep{DellaCiana2023}. \citet{Morrow1992} reported bands at 3750 and 3870~cm$^{-1}$, assigned to Si--OH stretching and combination vibrations, respectively, in close agreement with our experimental frequencies. Two further weak features at 1719 and 1499~cm$^{-1}$ are observed near the $\nu_2$ C=O stretching and $\nu_3$ CH$_2$ scissoring bands of \ce{H2CO}, respectively \citep{Schutte1993,Hudson2024}. These features may arise from residual \ce{H2CO} in the \ce{D2CO} sample.


\subsection{Matrix and deposition effects at 10 K}
\label{sec:matrix_effects}

\subsubsection{Binary ices}
\label{sec:binary_ices}
\begin{figure*}[t]
    \centering
    \includegraphics[width=\textwidth]{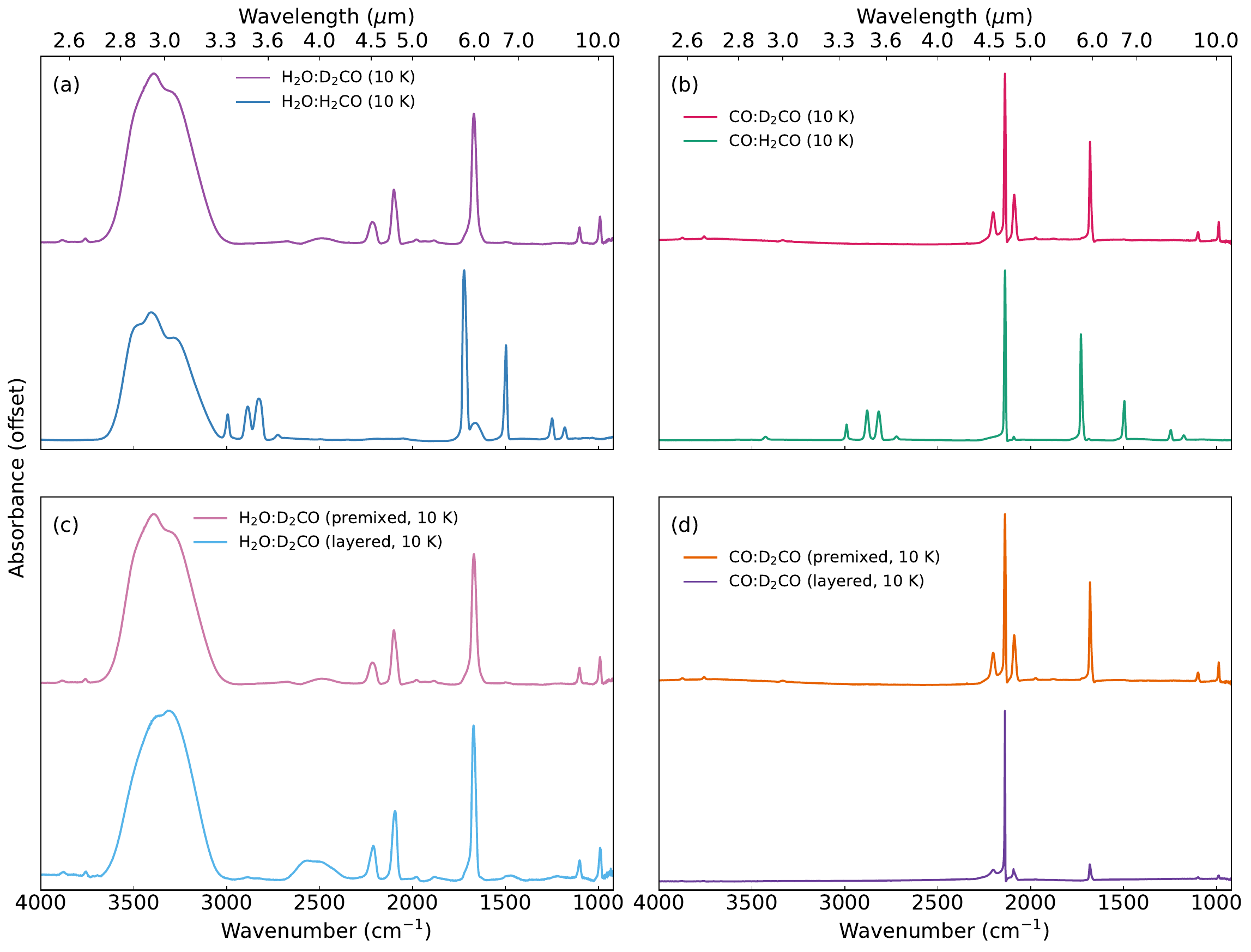}
    \caption{FTIR spectra of binary ice mixtures recorded at 10~K. (a) Premixed \ce{H2O}:\ce{D2CO} (upper) and \ce{H2O}:\ce{H2CO} (bottom); (b) premixed \ce{CO}:\ce{D2CO} (upper) and \ce{CO}:\ce{H2CO} (bottom); (c) \ce{H2O}:\ce{D2CO} premixed (upper) and layered (bottom); (d) \ce{CO}:\ce{D2CO} premixed (upper) and layered (bottom). The spectra were individually normalised and vertically offset for clarity; their relative scaling therefore does not represent differences in absolute absorbance. The corresponding non-normalised spectra are available as electronic material, with file names listed in Tables~\ref{tab:app_CO_H2CO}--\ref{tab:app_CO_D2CO_layers} of Appendix~\ref{app:ftir_data}.}
\label{fig:binary10K}
\end{figure*}

Figure~\ref{fig:binary10K} presents the binary ice spectra recorded at 10~K. Panels~(a) and (b) compare premixed \ce{H2O}:\ce{H2CO} and \ce{H2O}:\ce{D2CO} ices, and premixed \ce{CO}:\ce{H2CO} and \ce{CO}:\ce{D2CO} ices, respectively. Panels~(c) and (d) compare layered and premixed \ce{H2O}:\ce{D2CO} and \ce{CO}:\ce{D2CO} ices. We compare the band positions and profiles with those of the corresponding pure ices to examine the effects of matrix composition and, where possible, deposition method. The \ce{H2O}-containing spectra exhibit a broad O--H stretching envelope, reflecting the range of hydrogen-bonding environments in water ice; this envelope can overlap with nearby weaker features, making them more difficult to identify. By contrast, the \ce{CO}-containing mixtures generally retain narrower, more isolated bands, consistent with reduced broadening in the non-polar \ce{CO} matrix.

In panel~(a) of Fig.~\ref{fig:binary10K}, both premixed \ce{H2O}:\ce{D2CO} (upper spectrum) and \ce{H2O}:\ce{H2CO} (lower spectrum) show a broad O--H stretching envelope. In the upper spectrum, the envelope is centred near 3397~cm$^{-1}$ and has a structured, asymmetric profile with a shoulder towards lower wavenumbers. In the lower spectrum, it is centred near 3405~cm$^{-1}$ and extends towards a shoulder near 3284~cm$^{-1}$. This difference in profile suggests that water experiences distinct local environments in the two mixtures. Relative to pure \ce{D2CO}, the $\nu_5$ asymmetric CD$_2$ stretch shifts from 2209 to 2218~cm$^{-1}$, while the $\nu_1$ symmetric CD$_2$ stretch shifts from 2092 to 2100~cm$^{-1}$. The $2\nu_6$ and $2\nu_4$ overtones, involving the CD$_2$ rocking and wagging modes, shift from 1973 to 1979 and from 1880 to 1888~cm$^{-1}$, respectively \citep{Lohilahti2006,Hoyes1966}. The C=O stretching band, $\nu_2$, is observed at 1670~cm$^{-1}$, slightly below its pure-ice position of 1674~cm$^{-1}$ \citep{Santos2022}. 

At lower wavenumbers, the \ce{D2CO} $\nu_3$ scissoring band remains near 1101~cm$^{-1}$, while the $\nu_6$ rocking band shifts from 988 to 991~cm$^{-1}$ \citep{Santos2022}. The formaldehyde stretching bands occupy distinct isotopic regions: the \ce{H2CO} CH$_2$ bands appear near 2995, 2886, and 2829~cm$^{-1}$, while the corresponding \ce{D2CO} CD$_2$ bands occur near 2218 and 2100~cm$^{-1}$. Overall, relative to pure \ce{D2CO}, the identified bands in the premixed ice shift by approximately 3--9~cm$^{-1}$ to higher wavenumbers, except for the $\nu_3$ scissoring band, which remains near the same position, and the $\nu_2$ C=O band, which shifts by about 4~cm$^{-1}$ to lower wavenumbers.

The premixed CO:\ce{H2CO} spectrum (Fig.~\ref{fig:binary10K}(b)) shows the $\nu_2+\nu_6$ combination band at 2991~cm$^{-1}$, close to its pure-ice position. The $\nu_5$ asymmetric and $\nu_1$ symmetric CH$_2$ stretches shift from 2883 and 2821 to 2880 and 2818~cm$^{-1}$, while the combination band shifts from 2725 to 2723~cm$^{-1}$ \citep{Hudson2024,Bouilloud2015,Layssac2020}. The strong feature at 2138~cm$^{-1}$ is the CO stretching band; it is observed at the same position in the upper \ce{CO}:\ce{D2CO} spectrum, indicating no significant shift between the two CO-containing mixtures. The weaker feature at 2091~cm$^{-1}$ is close to the solid \ce{^{13}CO} band reported near 2092~cm$^{-1}$ \citep{Boogert2002}. 

The \ce{H2CO} $\nu_2$ C=O stretching band shifts from 1723 to 1730~cm$^{-1}$, while the $\nu_3$ scissoring, $\nu_6$ rocking, and $\nu_4$ out-of-plane wagging bands remain near their pure-ice positions, at 1496, 1246, and 1178~cm$^{-1}$, respectively \citep{Hudson2024,Bouilloud2015}. Thus, the CO matrix preserves the narrow, separated \ce{H2CO} bands while producing modest shifts, most notably in the C=O stretching mode. In the \ce{CO}:\ce{D2CO} mixture, the corresponding $\nu_5$ and $\nu_1$ CD$_2$ stretching bands are observed near 2202 and 2089~cm$^{-1}$, respectively, while the $\nu_2$ C=O stretching band appears near 1681~cm$^{-1}$. These lower frequencies relative to the corresponding \ce{H2CO} bands reflect the effect of isotopic substitution.

\subsubsection{Effect of deposition method}
\label{sec:binary_ices-dep-method}

In panel~(c) of Fig.~\ref{fig:binary10K}, the upper and lower spectra correspond to premixed and layered \ce{H2O}:\ce{D2CO} ices, respectively. Both show a broad O--H stretching envelope, centred near 3397~cm$^{-1}$ in the premixed ice and near 3411~cm$^{-1}$ in the layered ice; the latter also has a shoulder near 3318~cm$^{-1}$. These features are consistent with the water matrix \citep{Layssac2020}. Relative to pure \ce{D2CO}, the $\nu_5$ CD$_2$ stretching band shifts from 2209 to 2218~cm$^{-1}$ in the premixed ice and to 2211~cm$^{-1}$ in the layered ice. The $\nu_1$ band shifts from 2092 to 2100 and 2095~cm$^{-1}$, respectively. The $2\nu_6$ and $2\nu_4$ overtones occur at 1979 and 1888~cm$^{-1}$ in the premixed spectrum, and at 1977 and 1880~cm$^{-1}$ in the layered spectrum. The $\nu_2$ C=O band is observed at 1670~cm$^{-1}$ in the premixed ice and 1672~cm$^{-1}$ in the layered ice, slightly below its pure-ice position near 1674~cm$^{-1}$. At lower wavenumbers, the $\nu_3$ and $\nu_6$ bands occur near 1101 and 991~cm$^{-1}$ in both spectra. The principal \ce{D2CO} bands are therefore present in both deposition methods, with differences most apparent in the CD$_2$ stretching-band positions and the water-envelope profile.

In panel~(d) of Fig.~\ref{fig:binary10K}, the upper and lower spectra correspond to premixed and layered \ce{CO}:\ce{D2CO} ices, respectively. The \ce{D2CO} $\nu_5$ band appears near 2202 and 2201~cm$^{-1}$ in the premixed and layered spectra, respectively, shifted towards lower wavenumbers by 7 and 8~cm$^{-1}$ relative to its pure-ice position at 2209~cm$^{-1}$. The narrow CO band is observed near 2139~cm$^{-1}$. The $\nu_1$ CD$_2$ stretching band appears near 2089 and 2092~cm$^{-1}$ in the premixed and layered spectra, respectively, and is more prominent in the former. Of the two overtones identified in pure \ce{D2CO}, only $2\nu_6$ is resolved in the premixed ice, near 1973~cm$^{-1}$, while neither is identified in the layered ice. The $\nu_2$ C=O band is observed near 1681 and 1682~cm$^{-1}$ in the premixed and layered spectra, approximately 7 and 8~cm$^{-1}$ above its pure-ice position, respectively. At lower wavenumbers, the $\nu_3$ and $\nu_6$ bands remain close to their pure-ice positions, near 1099 and 988~cm$^{-1}$, respectively.


\begin{table*}[t]
\centering
\small
\setlength{\tabcolsep}{4pt}
\caption{Band assignments in the ternary \ce{D2CO}-containing ices and comparison with the corresponding binary mixtures. Positive and negative $\Delta\tilde{\nu}$ values denote shifts to higher and lower wavenumbers, respectively.}
\label{tab:ternary_assignments}
\begin{tabular}{llcl}
\hline\hline
Ternary mixture & Assignment & Observed position (cm$^{-1}$) & Comparison with binary mixture (cm$^{-1}$; $\Delta\tilde{\nu}$) \\
\hline
\multicolumn{4}{l}{\ce{CO}:\ce{H2O}:\ce{D2CO}} \\
& \ce{H2O} O--H stretch$^{a}$ & 3381& \ce{H2O}:\ce{D2CO}: 3397 ($-16$) \\
& \ce{D2CO} $\nu_1$ CD$_2$ stretch$^{b}$ & 2103& \ce{H2O}:\ce{D2CO}: 2100 ($+3$); \ce{CO}:\ce{D2CO}: 2089 ($+14$) \\
& CO stretch$^{c}$ & 2149, 2139& \ce{CO}:\ce{D2CO}: 2138 ($+11$, $+1$) \\
& \ce{D2CO} $\nu_2$ C=O stretch$^{b}$ & 1669 & \ce{H2O}:\ce{D2CO}: 1670 ($-1$); \ce{CO}:\ce{D2CO}: 1681 ($-12$) \\
& \ce{D2CO} $\nu_3$ CD$_2$ scissoring$^{b}$ & 1104 & \ce{H2O}:\ce{D2CO}: 1101 ($+3$); \ce{CO}:\ce{D2CO}: 1099 ($+5$) \\
& \ce{D2CO} $\nu_6$ CD$_2$ rocking$^{b}$ & 992 & \ce{H2O}:\ce{D2CO}: 991 ($+1$); \ce{CO}:\ce{D2CO}: 988 ($+4$) \\
\hline
\multicolumn{4}{l}{\ce{CO}:\ce{CO2}:\ce{D2CO}} \\
& \ce{CO2} $\nu_3$ asymmetric stretch$^{a}$ & 2343 (premixed); 2336 (layered) & \\
& \ce{^{13}CO2} $\nu_3$ asymmetric stretch$^{e}$ & 2278 (premixed); 2281 (layered) & \\
& CO stretch$^{c}$ & 2140 (premixed); 2138 (layered) & \ce{CO}:\ce{D2CO}: 2138 (premixed); 2139 (layered) ($+2$; $-1$) \\
& \ce{D2CO} $\nu_5$ CD$_2$ stretch$^{b}$ & 2210 (premixed); 2197 (layered) & \ce{CO}:\ce{D2CO}: 2202 (premixed); 2201 (layered) ($+8$; $-4$) \\
& \ce{D2CO} $\nu_1$ CD$_2$ stretch$^{b}$ & 2093 (premixed); 2088 (layered) & \ce{CO}:\ce{D2CO}: 2089 (premixed); 2092 (layered) ($+4$; $-4$) \\
& \ce{D2CO} $\nu_2$ C=O stretch$^{b}$ & 1677 (premixed); 1686 (layered) & \ce{CO}:\ce{D2CO}: 1681 (premixed); 1682 (layered) ($-4$; $+4$) \\
& \ce{D2CO} $\nu_3$ CD$_2$ scissoring$^{b}$ & 1101 (premixed); 1097 (layered) & \ce{CO}:\ce{D2CO}: 1099 (both) ($+2$; $-2$) \\
& \ce{D2CO} $\nu_6$ CD$_2$ rocking$^{b}$ & 989 (both) & \ce{CO}:\ce{D2CO}: 988 (both) ($+1$) \\
\hline
\multicolumn{4}{l}{\ce{CO2}:\ce{H2O}:\ce{D2CO}} \\
& \ce{H2O} O--H stretch$^{d}$ & 3404 (premixed); 3407 (layered) & \ce{H2O}:\ce{D2CO}: 3397 (premixed); 3411 (layered) ($+7$; $-4$) \\
& \ce{CO2} $\nu_3$ asymmetric stretch$^{a}$ & 2343 (both) & \\
& \ce{^{13}CO2} $\nu_3$ asymmetric stretch$^{e}$ & 2278 (both) & \\
& \ce{D2CO} $\nu_5$ CD$_2$ stretch$^{b}$ & 2222 (premixed); 2225 (layered) & \ce{H2O}:\ce{D2CO}: 2218 (premixed); 2211 (layered) ($+4$; $+14$) \\
& \ce{D2CO} $\nu_1$ CD$_2$ stretch$^{b}$ & 2102 (premixed); 2103 (layered) & \ce{H2O}:\ce{D2CO}: 2100 (premixed); 2095 (layered) ($+2$; $+8$) \\
& \ce{D2CO} $\nu_2$ C=O stretch$^{b}$ & 1670 (premixed); 1669 (layered) & \ce{H2O}:\ce{D2CO}: 1670 (premixed); 1672 (layered) ($0$; $-3$) \\
& \ce{D2CO} $\nu_3$ CD$_2$ scissoring$^{b}$ & 1102 (premixed); 1103 (layered) & \ce{H2O}:\ce{D2CO}: 1101 (both) ($+1$; $+2$) \\
& \ce{D2CO} $\nu_6$ CD$_2$ rocking$^{b}$ & 991 (both) & \ce{H2O}:\ce{D2CO}: 991 (both) ($0$) \\
\hline
\end{tabular}
\tablefoot{
$^{a}$ \citet{Bouilloud2015};
$^{b}$ \citet{Santos2022};
$^{c}$ \citet{Bouwman2007};
$^{d}$ \citet{Layssac2020};
$^{e}$ \citet{Isokoski2013}.
Shifts of 1~cm$^{-1}$ are comparable to the instrumental spectral resolution and are therefore not considered significant.}
\end{table*}


\subsection{Ternary ice mixtures: matrix polarity and deposition method}
\label{sec:ternary_ices-dep-method}
\begin{figure}[htbp]
    \centering
    \includegraphics[width=\columnwidth]{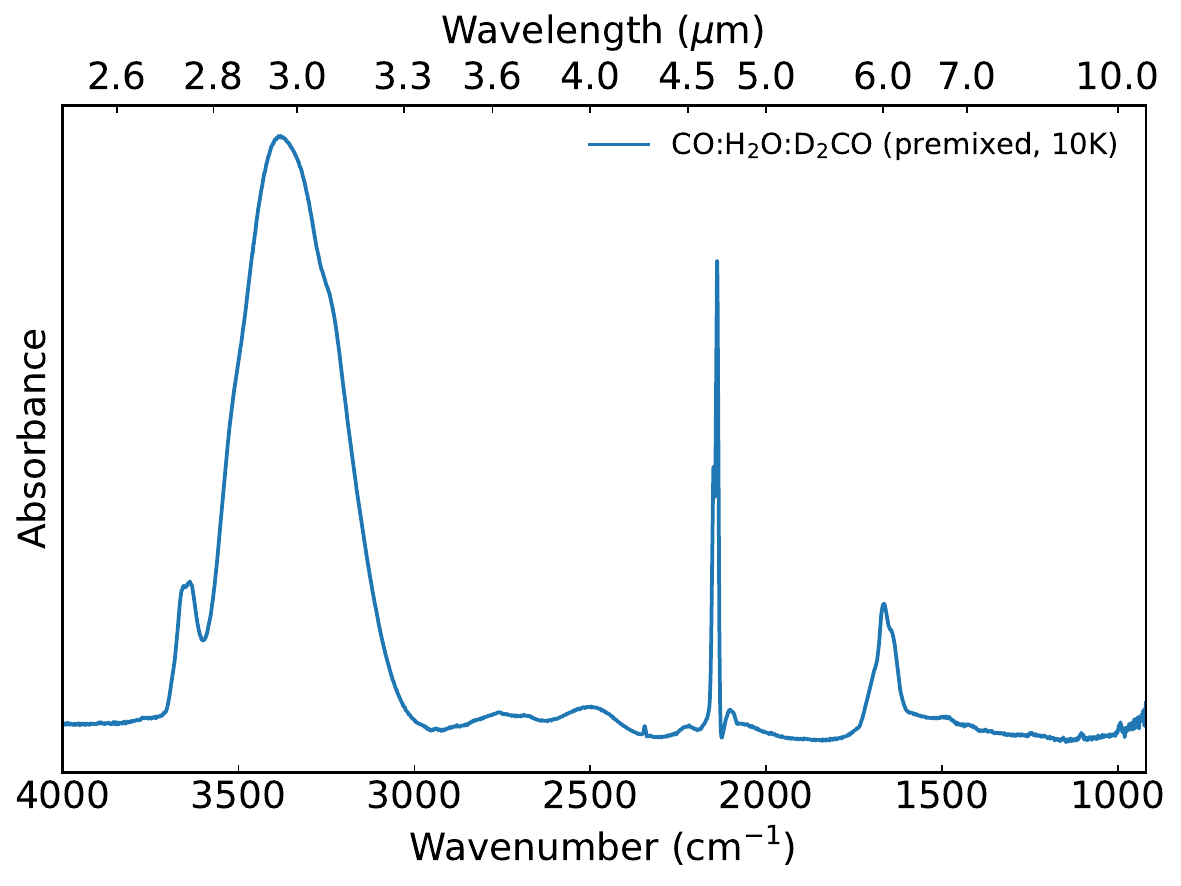}
    \caption{FTIR spectrum of premixed \ce{CO}:\ce{H2O}:\ce{D2CO} ice recorded at 10~K. The corresponding spectral data are available as electronic material; the file name is listed in Appendix~\ref{app:ftir_data}, Table~\ref{tab:app_CO_H2O_D2CO}.}
    \label{fig:ternary10K-CO-H2O}
\end{figure}

In the previous subsection, we compared \ce{H2O}- and CO-containing binary ices separately. Figure~\ref{fig:ternary10K-CO-H2O} shows a premixed ternary ice in which \ce{D2CO} is embedded in a matrix containing polar \ce{H2O} and apolar CO. In addition to the broad O--H stretching envelope, a distinct band near 3637~cm$^{-1}$ (2.750~$\mu$m) is clearly resolved on its high-wavenumber side. This signature corresponds to the dangling-OH stretch of water molecules interacting with CO. In laboratory \ce{H2O}:\ce{CO} ices, this interaction shifts the dangling-OH absorption from the positions observed in pure amorphous water to a broad band near 3635--3639~cm$^{-1}$ (2.751--2.748~$\mu$m) \citep{BuchDevlin1991,Lauck2015}. \citet{McClure2023} reported the same feature near 3650~cm$^{-1}$ (2.74~$\mu$m) in JWST spectra of Chamaeleon~I, while \citet{Noble2024} detected features near 3700~cm$^{-1}$ (2.703~$\mu$m) and 3632~cm$^{-1}$ (2.753~$\mu$m) and discussed their use as probes of ice morphology and interactions with other molecular species. The broad O--H stretching envelope peaks near 3381~cm$^{-1}$, about 16~cm$^{-1}$ below its position in the premixed \ce{H2O}:\ce{D2CO} binary ice. The CO stretching band exhibits two peaks near 2149 and 2139~cm$^{-1}$ \citep{Bouwman2007,Bouilloud2015,GonzalezDiaz2025}. The lower-wavenumber peak remains close to the CO band in the premixed \ce{CO}:\ce{D2CO} binary ice, whereas the feature at 2149~cm$^{-1}$ is consistent with CO interacting with \ce{H2O} in mixed ices \citep{Bouwman2007}.

\begin{figure}[!t]
    \centering
    \includegraphics[width=\columnwidth]{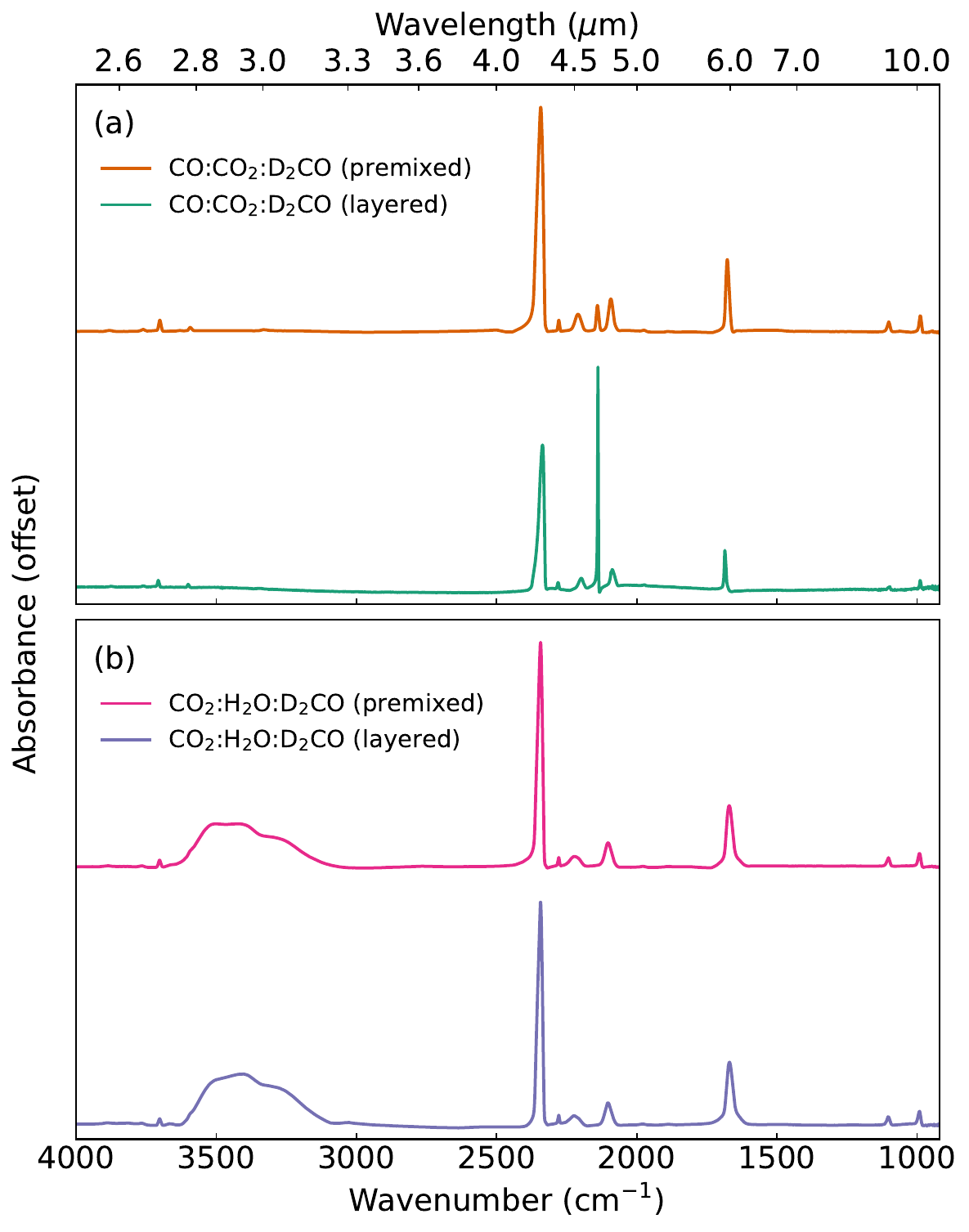}
    \caption{FTIR spectra of ternary ices containing \ce{D2CO}, recorded at 10~K. Panel~(a) compares layered (bottom) and premixed (upper) \ce{CO}:\ce{CO2}:\ce{D2CO} ices; panel~(b) compares layered (bottom) and premixed (upper) \ce{CO2}:\ce{H2O}:\ce{D2CO} ices. The spectra were individually normalised and vertically offset for clarity; their plotted heights therefore do not represent relative absolute absorbances between samples. The corresponding non-normalised spectra are available as electronic material; their file names are listed in Appendix~\ref{app:ftir_data}, Tables~\ref{tab:app_CO2_CO_D2CO_layers} to \ref{tab:app_CO2_D2CO_H2O_premix}.}
    \label{fig:ternary10K}
\end{figure}

The \ce{D2CO} $\nu_1$ symmetric CD$_2$ stretch occurs near 2103~cm$^{-1}$, about 11~cm$^{-1}$ above its pure-ice position, 3~cm$^{-1}$ above its position in premixed \ce{H2O}:\ce{D2CO}, and 14~cm$^{-1}$ above that in premixed \ce{CO}:\ce{D2CO} \citep{Santos2022}. The broad $\nu_2$ C=O stretching band is centred near 1669~cm$^{-1}$, approximately 5~cm$^{-1}$ below its pure-ice position; it remains near the same position as in premixed \ce{H2O}:\ce{D2CO} and is shifted towards lower wavenumbers by about 12~cm$^{-1}$ relative to premixed \ce{CO}:\ce{D2CO}. Finally, the $\nu_3$ CD$_2$ scissoring and $\nu_6$ CD$_2$ rocking bands occur near 1104 and 992~cm$^{-1}$, respectively, only a few wavenumbers above their pure-ice and binary-mixture positions \citep{Santos2022}.

In panel~(a) of Fig.~\ref{fig:ternary10K}, the principal \ce{CO2} $\nu_3$ asymmetric stretching band is observed at 2343~cm$^{-1}$ in the premixed ice and 2336~cm$^{-1}$ in the layered ice, consistent with low-temperature \ce{CO2} ice measurements \citep{Bouilloud2015,GerakinesHudson2015,GonzalezDiaz2025}. The band is narrow in both spectra. A weaker feature at 2278~cm$^{-1}$ in the premixed ice and 2281~cm$^{-1}$ in the layered ice is assigned to the $\nu_3$ asymmetric stretch of \ce{^{13}CO2} \citep{Isokoski2013}. The \ce{D2CO} $\nu_5$ CD$_2$ stretching band occurs at 2210~cm$^{-1}$ in the premixed ice and 2197~cm$^{-1}$ in the layered ice. The CO stretching feature is observed at 2140 and 2138~cm$^{-1}$, respectively. The \ce{D2CO} $\nu_1$ CD$_2$ stretch shifts from 2093~cm$^{-1}$ in the premixed ice to 2088~cm$^{-1}$ in the layered ice, whereas the $\nu_2$ C=O stretching band shifts in the opposite direction, from 1677 to 1686~cm$^{-1}$. At lower wavenumbers, the $\nu_3$ CD$_2$ scissoring band occurs at 1101~cm$^{-1}$ in the premixed ice and 1097~cm$^{-1}$ in the layered ice; the $\nu_6$ CD$_2$ rocking band remains near 989~cm$^{-1}$ in both spectra \citep{Santos2022}.

In panel~(b) of Fig.~\ref{fig:ternary10K}, a weak feature near 3702~cm$^{-1}$ is present in both spectra, alongside the broad O--H stretching envelope. It lies near the dangling-OH bands reported for amorphous water ice \citep{BuchDevlin1991,Lauck2015}. The envelope is broad in both ices, with maxima near 3404~cm$^{-1}$ in the premixed spectrum and 3407~cm$^{-1}$ in the layered spectrum. The \ce{CO2} $\nu_3$ stretch occurs near 2343~cm$^{-1}$ in both samples, consistent with low-temperature \ce{CO2} ice measurements \citep{Bouilloud2015,GerakinesHudson2015,GonzalezDiaz2025}. 
The \ce{D2CO} $\nu_5$ band is observed near 2222~cm$^{-1}$ in the premixed ice and 2225~cm$^{-1}$ in the layered ice. 
The $\nu_1$ CD$_2$ stretching and $\nu_2$ C=O stretching bands remain near 2102--2103 and 1669--1670~cm$^{-1}$, respectively, in both spectra. At lower wavenumbers, the $\nu_3$ CD$_2$ scissoring and $\nu_6$ rocking bands also remain near 1102--1103 and 991~cm$^{-1}$, respectively \citep{Santos2022}.

Relative to pure \ce{D2CO}, most band shifts in the ternary ices are comparable in magnitude to those observed in the corresponding binary mixtures. Some modes, particularly the $\nu_5$ and $\nu_1$ CD$_2$ stretches in \ce{CO2}:\ce{H2O}:\ce{D2CO} and the $\nu_2$ C=O stretch in layered \ce{CO}:\ce{CO2}:\ce{D2CO}, show larger shifts. The ternary matrices therefore do not uniformly increase the shifts; their effects depend on the vibrational mode and ice composition. The assigned bands and their shifts relative to the corresponding binary mixtures are summarised in Table~\ref{tab:ternary_assignments}.


\subsection{Annealing of pure and mixed ices}
\label{sec:annealing}

\begin{figure}[htbp]
    \centering
    \includegraphics[width=\columnwidth]{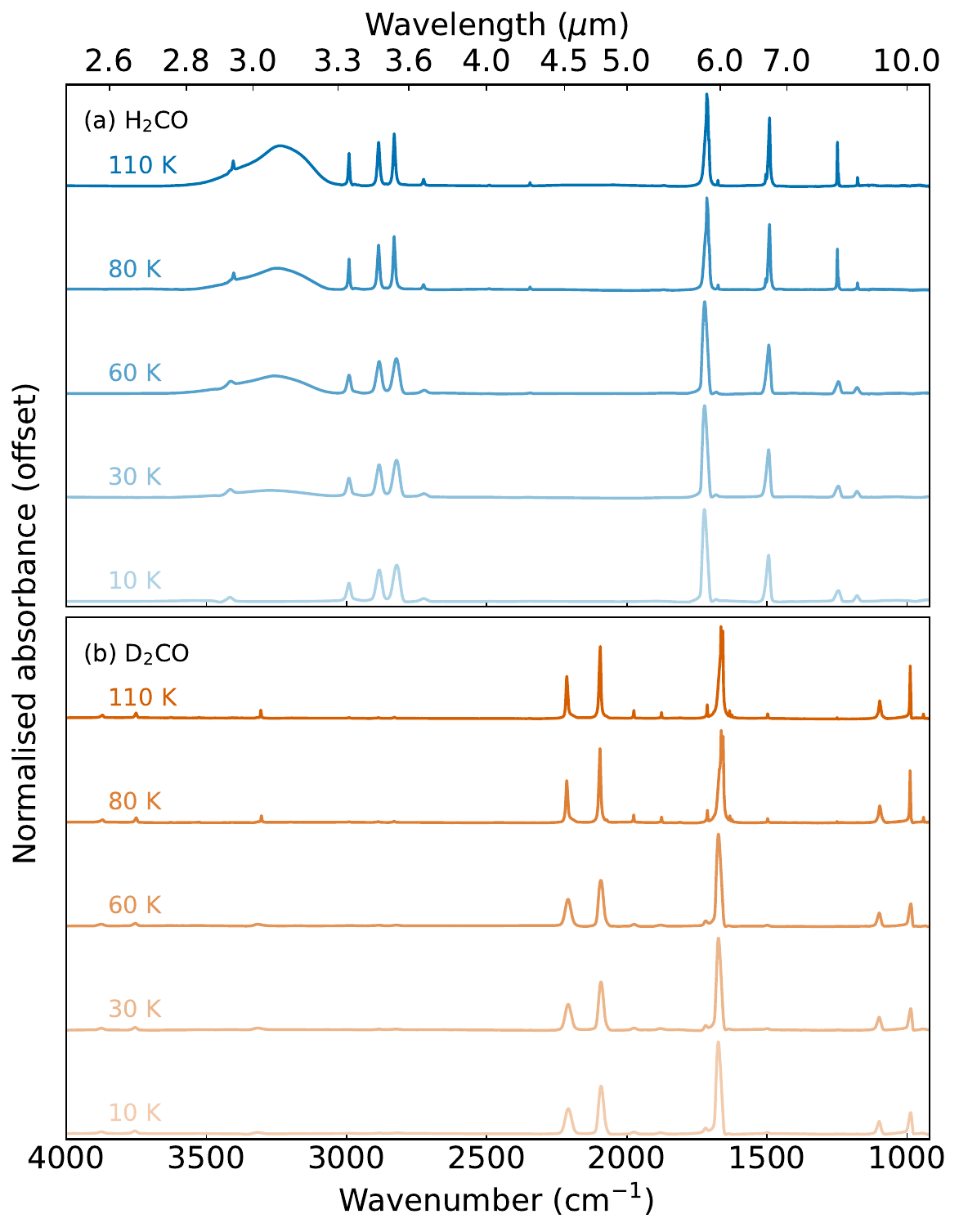}
    \caption{FTIR spectra of pure (a) \ce{H2CO} and (b) \ce{D2CO} ices recorded during annealing from 10 to 110~K. The spectra were individually normalised and vertically offset for clarity; therefore, their plotted intensities do not represent absolute absorbance.}
    \label{fig:annealing_pure}
\end{figure}

The spectra for all experiments were recorded during annealing until the formaldehyde absorption bands were no longer detectable. The spectral evolution is presented up to 110~K, the highest temperature at which formaldehyde bands remain identifiable in some samples. In other samples, these bands disappear at lower temperatures, consistent with thermal desorption \citep{Noble2012,Layssac2026}. Residual features observed near 3200--3400~cm$^{-1}$ at higher temperatures in some CO-containing mixtures (Figs.~\ref{fig:annealing_CO_D2CO} and~\ref{fig:annealing_CO_CO2_D2CO}) are associated with residual \ce{H2O}, whose O--H stretching band lies within this spectral region \citep{Bouilloud2015,Escribano2025}.
Figure~\ref{fig:annealing_pure} presents the FTIR spectra of pure \ce{H2CO} and \ce{D2CO} ices during annealing from 10 to 110~K. In both ices, the principal absorption bands remain close to their initial positions, while several features become narrower and more clearly resolved during annealing, particularly between 60 and 80~K. These changes are consistent with structural reorganisation of the ices and agree with the crystallisation of pure \ce{H2CO} near 80~K reported by \citet{Hudson2024}. The corresponding files are listed as electronic material in Appendix~\ref{app:ftir_data}, Tables~\ref{tab:app_H2CO} and~\ref{tab:app_D2CO}. 

\subsubsection{Binary mixtures}

\begin{figure}[htbp]
    \centering
    \includegraphics[width=\columnwidth]{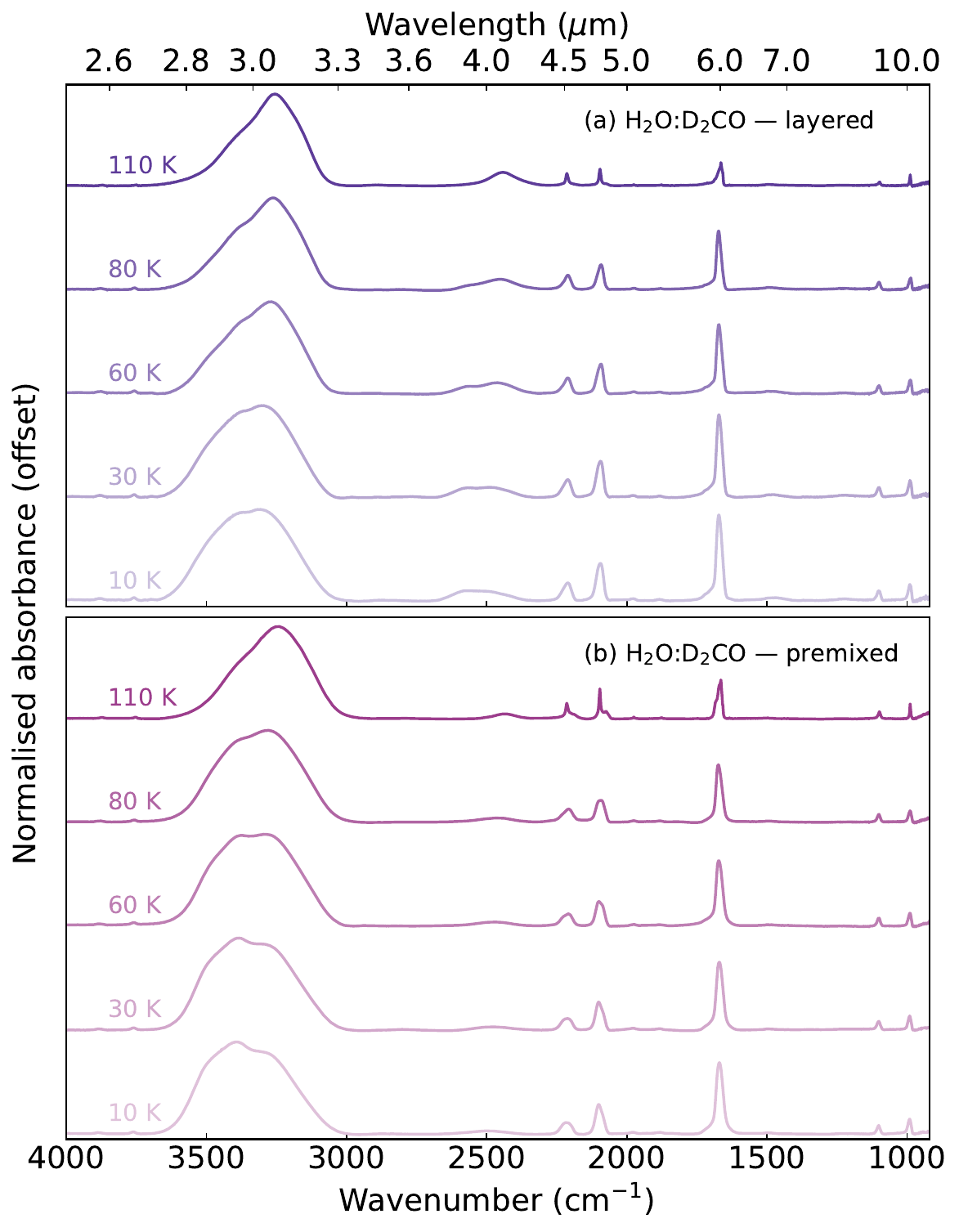}
    \caption{FTIR spectra of layered (a) and premixed (b) \ce{H2O}:\ce{D2CO} ices recorded during annealing from 10 to 110~K. The spectra at each temperature were individually normalised and vertically offset for clarity; therefore, their plotted intensities do not represent absolute absorbance. The corresponding absorbance data are provided as electronic material in Appendix~\ref{app:ftir_data}, Tables~\ref{tab:app_H2O_D2CO_layers} and~\ref{tab:app_H2O_D2CO_premix}.}
    \label{fig:annealing_H2O_D2CO}
\end{figure}

The annealing behaviour of the binary \ce{H2O}:\ce{D2CO} ices is shown in Fig.~\ref{fig:annealing_H2O_D2CO}, with the layered in panel~(a) and the premixed in panel~(b). In both samples, the broad O--H stretching envelope changes profile during annealing, while the principal \ce{D2CO} bands remain at approximately their 10~K positions and become narrower and more clearly resolved. The changes in the O--H stretching profile may reflect structural reorganisation of the water ice matrix during annealing, consistent with the temperature-dependent infrared properties of water ice reported by \citet{Escribano2025}. The \ce{D2CO} bands are still identifiable at 110~K in both spectra, but are no longer detectable at 120~K, consistent with complete thermal desorption of \ce{D2CO}.

\begin{figure}[htbp]
    \centering
    \includegraphics[width=\columnwidth]{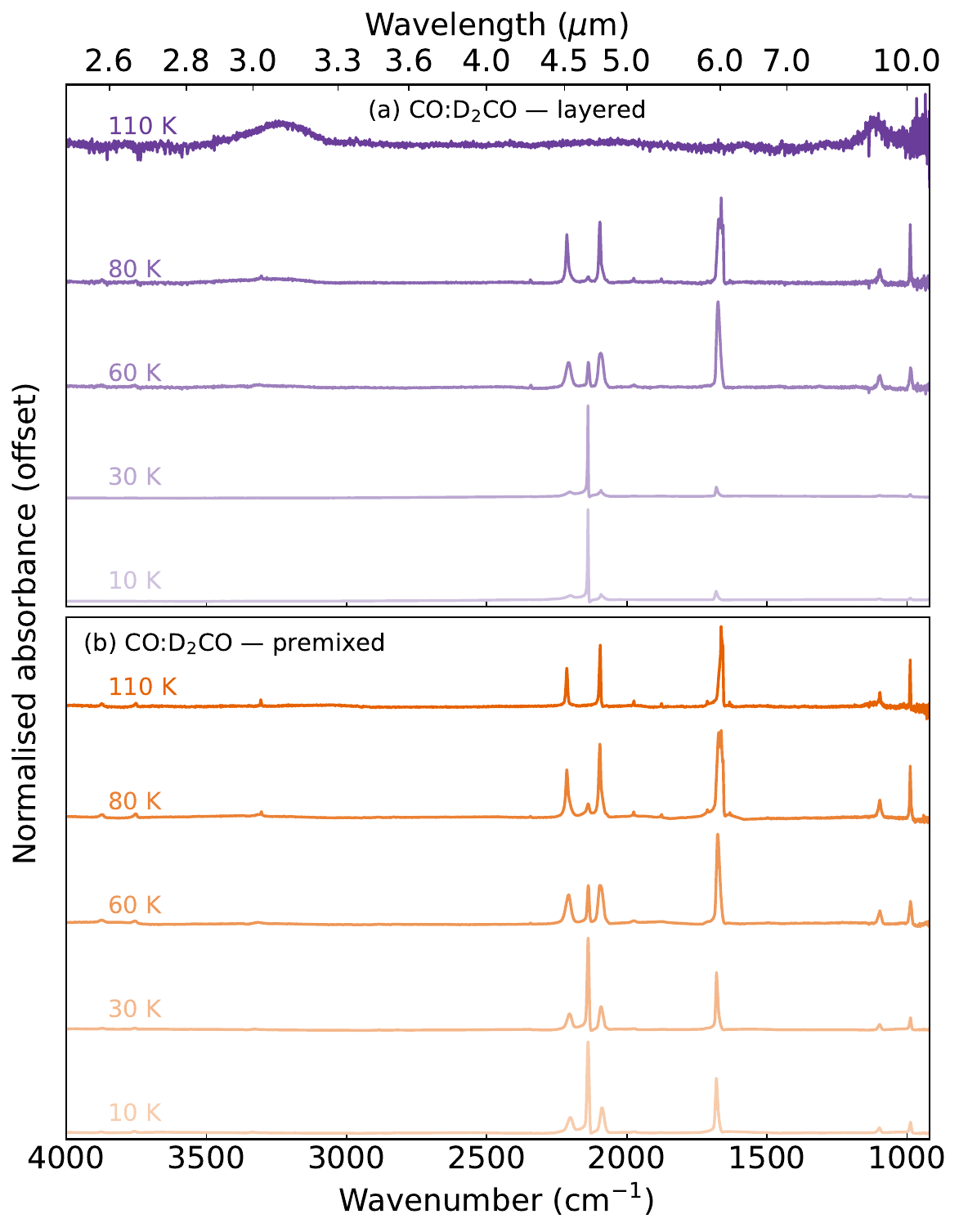}
    \caption{FTIR spectra of layered (a) and premixed (b) \ce{CO}:\ce{D2CO} ices recorded during annealing from 10 to 110~K. The spectra at each temperature were individually normalised and vertically offset for clarity; therefore, their plotted intensities do not represent absolute absorbance. The corresponding absorbance data are provided as electronic material in Appendix~\ref{app:ftir_data}, Tables~\ref{tab:app_CO_D2CO_layers} and~\ref{tab:app_CO_D2CO_premix}.}
    \label{fig:annealing_CO_D2CO}
\end{figure}

Figure~\ref{fig:annealing_CO_D2CO} compares the layered and premixed \ce{CO}:\ce{D2CO} ices in panels~(a) and (b), respectively. In both samples, the CO stretching band near 2138~cm$^{-1}$ remains detectable at 30~K and above, even though multilayer CO typically desorbs near 28--30~K and its desorption temperature depends on coverage and substrate \citep{Noble2012CO}. Its persistence is consistent with retention of CO in the \ce{D2CO}-containing ice. The CO band remains visible to higher temperatures in the premixed spectrum; in the layered spectrum, it persists at intermediate temperatures but becomes difficult to distinguish from the noise at 110~K. The \ce{D2CO} band profiles become more clearly resolved during annealing, particularly between 30 and 80~K, suggesting structural reorganisation of the ice. The \ce{D2CO} bands are no longer discernible at 110~K in the layered sample, consistent with complete desorption by that temperature, whereas they remain visible in the premixed sample. For comparison, laboratory measurements place the desorption of \ce{H2CO} broadly around 90--110~K, with its behaviour depending on the surface and ice matrix \citep{Noble2012}. The band profiles therefore indicate that the two deposition methods affect the high-temperature retention of both CO and \ce{D2CO}. Since the spectra are normalised, they do not allow the retained amounts to be quantified from band heights.

\subsubsection{Ternary mixtures}

\begin{figure}[htbp]
    \centering
    \includegraphics[width=\columnwidth]{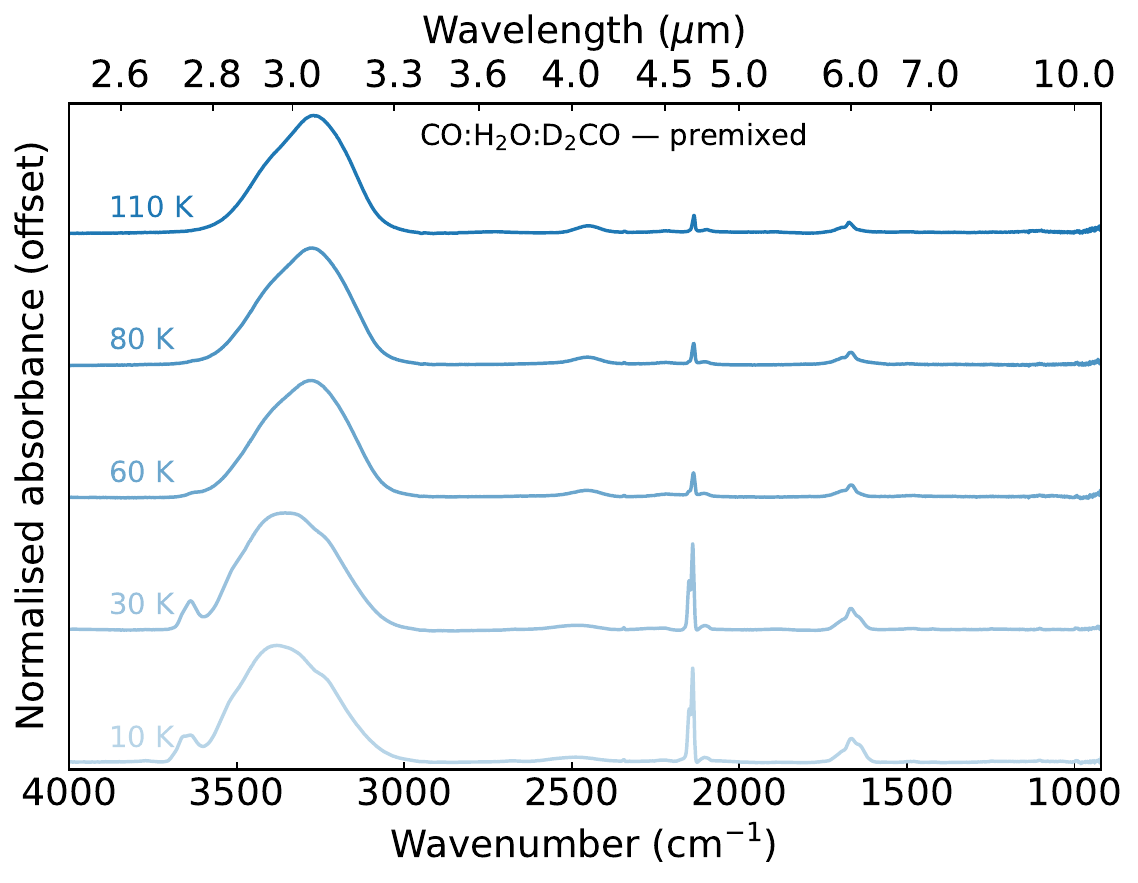}
    \caption{FTIR spectra of premixed \ce{CO}:\ce{H2O}:\ce{D2CO} ice recorded during annealing from 10 to 110~K. The spectra at each temperature were individually normalised and vertically offset for clarity; therefore, their plotted intensities do not represent absolute absorbance. The corresponding absorbance data are provided as electronic material in Appendix~\ref{app:ftir_data}, Table~\ref{tab:app_CO_H2O_D2CO}.}
    \label{fig:annealing_CO_H2O_D2CO}
\end{figure}

In the premixed \ce{CO}:\ce{H2O}:\ce{D2CO} ice shown in Fig.~\ref{fig:annealing_CO_H2O_D2CO}, the feature near 3637~cm$^{-1}$ (2.750~$\mu$m) is prominent at lower temperatures but is no longer resolved from 60~K onward. Its loss of resolution during annealing is consistent with restructuring of the amorphous water matrix and a reduction in dangling-OH sites; a similar loss of the two-coordinated surface-water component near 60~K was reported by \citet{BuchDevlin1991}. The broad O--H stretching envelope also becomes less structured as the temperature rises. The CO stretching band near 2140~cm$^{-1}$ exhibits a double-peaked profile, as observed at 10~K in Fig.~\ref{fig:ternary10K-CO-H2O}, consistent with interactions between CO and \ce{H2O} \citep{Bouwman2007}. Both the CO stretching band and the \ce{D2CO} C=O stretching band near 1670~cm$^{-1}$ remain identifiable up to 110~K and retain approximately their initial positions.

\begin{figure}[htbp]
    \centering
    \includegraphics[width=\columnwidth]{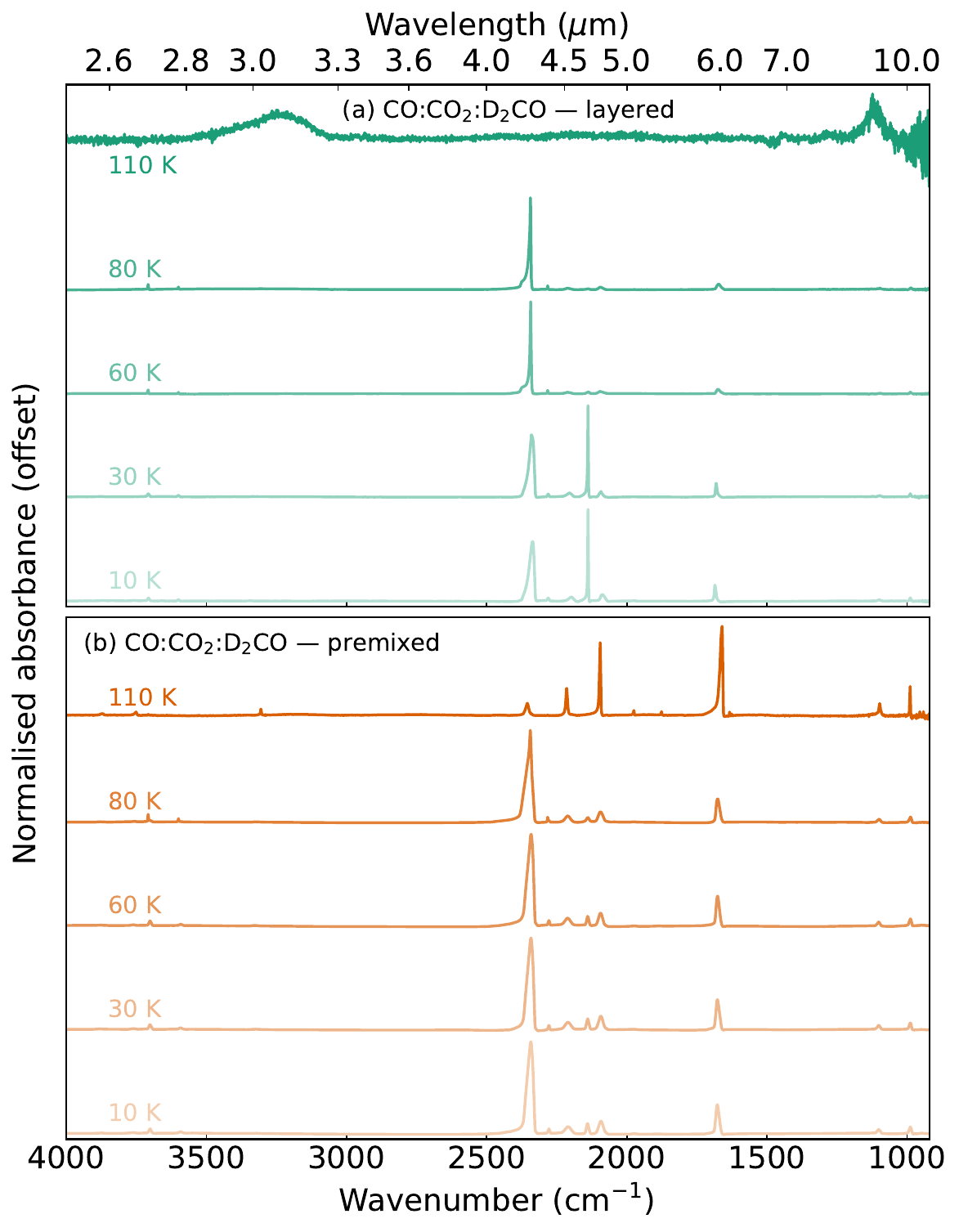}
    \caption{FTIR spectra of layered (a) and premixed (b) \ce{CO}:\ce{CO2}:\ce{D2CO} ices recorded during annealing from 10 to 110~K. The spectra at each temperature were individually normalised and vertically offset for clarity; therefore, their plotted intensities do not represent absolute absorbance. The corresponding absorbance data are provided as electronic material in Appendix~\ref{app:ftir_data}, Tables~\ref{tab:app_CO2_CO_D2CO_layers} and~\ref{tab:app_CO_D2CO_CO2}.}
    \label{fig:annealing_CO_CO2_D2CO}
\end{figure}

\begin{figure}[htbp]
    \centering
    \includegraphics[width=\columnwidth]{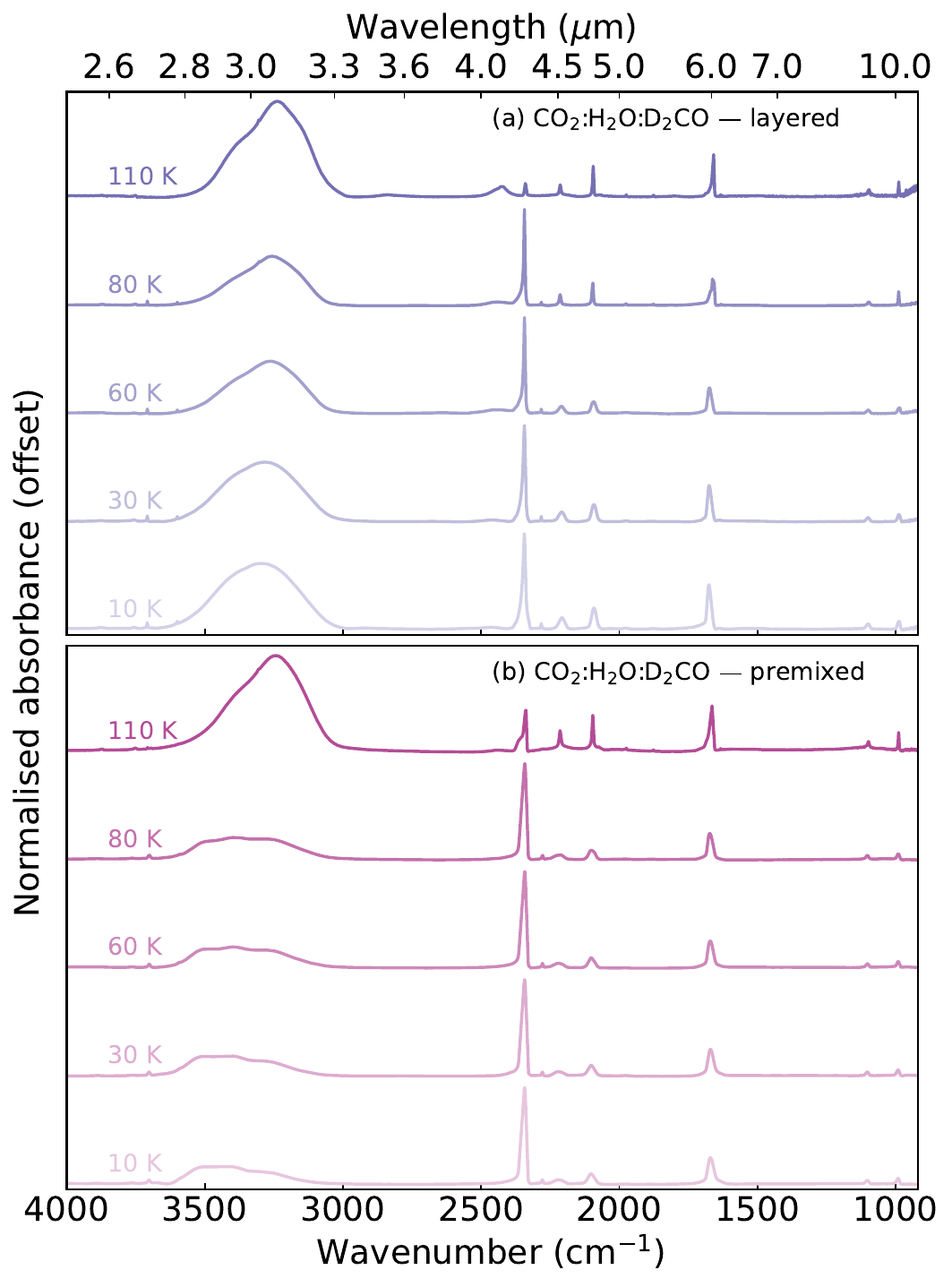}
    \caption{FTIR spectra of layered (a) and premixed (b) \ce{CO2}:\ce{H2O}:\ce{D2CO} ices recorded during annealing from 10 to 110~K. The spectra at each temperature were individually normalised and vertically offset for clarity; therefore, their plotted intensities do not represent absolute absorbance. The corresponding absorbance data are provided as electronic material in Appendix~\ref{app:ftir_data}, Tables~\ref{tab:app_CO2_D2CO_H2O_layers} and~\ref{tab:app_CO2_D2CO_H2O_premix}.}
    \label{fig:annealing_CO2_H2O_D2CO}
\end{figure}

In Fig.~\ref{fig:annealing_CO_CO2_D2CO}, panel~(a) shows the layered \ce{CO}:\ce{CO2}:\ce{D2CO} ice, and panel~(b) shows the premixed ice. In both spectra, the \ce{CO2} asymmetric stretching band near 2340~cm$^{-1}$ and the CO stretching band around 2140~cm$^{-1}$ remain identifiable during annealing. The \ce{D2CO} bands retain approximately their initial positions: $\nu_5$ near 2200~cm$^{-1}$, $\nu_1$ around 2090~cm$^{-1}$, and the $\nu_2$ C=O stretch near 1680~cm$^{-1}$. As the temperature increases, the bands become narrower and better defined, particularly in the premixed spectrum. At 110~K, the bands of the layered ice are no longer discernible, consistent with desorption of its components by this temperature. The remaining spectral features are attributed to background noise and residual water in the vacuum chamber, with no identifiable bands from the original mixture. By contrast, the \ce{D2CO} bands remain identifiable in the premixed ice. The earlier disappearance of the \ce{D2CO} bands in the layered sample compared with the premixed ice indicates that the deposition configuration influences the thermal evolution of the mixture. A similar behaviour is observed in the binary \ce{CO}:\ce{D2CO} ices (Fig.~\ref{fig:annealing_CO_D2CO}), suggesting that this difference is not specifically associated with the presence of \ce{CO2}.


In Fig.~\ref{fig:annealing_CO2_H2O_D2CO}, panel~(a) shows the layered \ce{CO2}:\ce{H2O}:\ce{D2CO} ice, and panel~(b) shows the premixed ice. In both spectra, the broad O--H stretching envelope changes profile during annealing, while remaining broad and centred near 3400~cm$^{-1}$. The \ce{CO2} $\nu_3$ asymmetric stretch near 2340~cm$^{-1}$ and the principal \ce{D2CO} bands near 2220, 2100, and 1670~cm$^{-1}$ remain identifiable through 110~K. Their positions change little over the displayed temperature range, while several of the narrower features become more clearly resolved as the temperature increases. Unlike the layered \ce{CO}:\ce{CO2}:\ce{D2CO} ice, the bands of the layered sample remain visible at 110~K. Thus, in this \ce{CO2}:\ce{H2O}:\ce{D2CO} mixture, both deposition methods retain identifiable \ce{D2CO} features to the highest displayed temperature.

\section{Astrophysical implications}
\label{sec:discussion}

The astronomical detection of deuterated formaldehyde in star-forming regions has motivated its use in studies of deuterium fractionation and the chemical history of protostellar material. Observations of \ce{D2CO} and other formaldehyde isotopologues toward low-mass protostars provide benchmarks for chemical models, although the formation pathways of formaldehyde are not yet uniquely established \citep{Loinard2002,Parise2006}.
Recent JWST observations have expanded the inventory of species identified in interstellar ices, including the rare isotopologues \ce{^{13}CO2} and \ce{^{13}CO} \citep{McClure2023} and HDO \citep{Slavicinska2024}. Interpreting these isotopic features requires laboratory spectra that account for the surrounding ice, since matrix composition and structure can change band positions and profiles \citep{Boogert2015,Bouwman2007,Mueller2021}. The pure, binary, and ternary \ce{D2CO}-ice spectra presented here provide reference data for examining these effects in water-rich and CO-containing environments, as well as in layered and premixed ices.
These spectra provide laboratory references for interpreting how formaldehyde bands respond to different ice matrices and thermal conditions. Along protostellar lines of sight, temperature gradients can produce contributions from ice components with different formation and deposition histories, while subsequent heating can alter their band profiles through processes such as segregation. Comparing astronomical spectra with laboratory measurements can therefore help assess the ice environments and degrees of thermal processing present in protostellar regions \citep{Boogert2015,Oberg2009,Brunken2024}. The associated spectral data are provided in Appendix~\ref{app:ftir_data} for quantitative comparison with astronomical observations and model spectra.

\section{Conclusions}
\label{sec:conclusions}

This study presents FTIR reference spectra of pure \ce{H2CO} and \ce{D2CO} ices and of binary and ternary \ce{D2CO}-containing mixtures deposited at 10~K. The pure-ice spectra establish the principal vibrational assignments and show the expected shifts upon deuteration. In the mixtures, the \ce{D2CO} bands remain identifiable, but their positions and profiles vary with matrix composition. Water produces a broad O--H stretching envelope, whereas CO- and \ce{CO2}-containing matrices show distinct changes in the formaldehyde bands. The ternary spectra also display features from the additional matrix components, including the \ce{CO2} stretching band and its \ce{^{13}CO2} counterpart.

The comparison between layered and premixed samples shows that deposition method can affect band positions and profiles, although the spectra are often similar. The size and direction of the shifts depend on the vibrational mode and matrix composition; therefore, no single correction can be applied to all \ce{D2CO} bands. These results provide laboratory references for interpreting isotopologue features in astronomical ice spectra and for distinguishing matrix-induced changes from those associated with isotopic substitution.

During annealing, the principal band positions remain broadly consistent with those measured at 10~K, while many features become narrower and more clearly resolved. These spectral changes are consistent with structural reorganisation of the ices, particularly between 60 and 80~K. The thermal behaviour of \ce{D2CO} depends on the ice composition and deposition method. In the \ce{H2O}-containing mixtures, the \ce{D2CO} bands are still detectable at 110~K. By contrast, in the \ce{CO}:\ce{D2CO} and \ce{CO}:\ce{CO2}:\ce{D2CO} mixtures, the bands disappear at lower temperatures in the layered samples but persist to higher temperatures in their premixed counterparts. These differences highlight the influence of ice composition and deposition configuration on the thermal retention of \ce{D2CO}. Together with the spectra and associated data provided in Appendix~\ref{app:ftir_data}, these measurements can support the interpretation and modelling of how ice composition, structure, and thermal processing affect the infrared signatures of deuterated formaldehyde.

\section*{Data availability}

All laboratory spectra acquired during this study are openly
available at [Link]


\begin{acknowledgements}
      This work was supported by the Max Planck Society. We thank Christian Deysenroth and his team for designing and fabricating the sample holder specifically developed for this experimental setup, as well as for their continued technical support and assistance with laboratory development. \end{acknowledgements}

%

\bibliographystyle{bibtex/aa}
\bibliography{bibtex/References}







   
  



\clearpage
\onecolumn

\begin{appendix}

\section{Experimental infrared spectroscopic data}
\label{app:ftir_data}

The complete baseline-corrected FTIR spectra of pure \ce{H2CO} and \ce{D2CO} ices and their binary and ternary mixtures are provided as downloadable electronic tables. Each dataset contains six columns: the first column lists the wavenumber (cm$^{-1}$), while columns 2--6 provide the corresponding experimental absorbance values at five temperatures, as identified in the column headers. The data are presented without additional normalisation or intensity scaling. The electronic files are provided in CSV format for archival distribution alongside the manuscript.\\


\refstepcounter{table}
\label{tab:app_H2CO}

\noindent
\textbf{Table \thetable.}
Baseline-corrected FTIR spectra of pure
\ce{H2CO} ice at 10, 30, 60, 80, and 110 K.

\par\noindent
\textit{Electronic file:}
\texttt{\detokenize{Table_S01_H2CO_pure_FTIR.csv}}
\par\medskip


\refstepcounter{table}
\label{tab:app_D2CO}

\noindent
\textbf{Table \thetable.}
Baseline-corrected FTIR spectra of pure
\ce{D2CO} ice at 10, 30, 60, 80, and 110 K.

\par\noindent
\textit{Electronic file:}
\texttt{\detokenize{Table_S02_D2CO_pure_FTIR.csv}}
\par\medskip


\refstepcounter{table}
\label{tab:app_CO_H2CO}

\noindent
\textbf{Table \thetable.}
Baseline-corrected FTIR spectra of premixed
CO + \ce{H2CO} ice at 10, 30, 70, 90,
and 110 K.

\par\noindent
\textit{Electronic file:}
\texttt{\detokenize{Table_S03_CO_H2CO_premixed_FTIR.csv}}
\par\medskip


\refstepcounter{table}
\label{tab:app_H2O_H2CO}

\noindent
\textbf{Table \thetable.}
Baseline-corrected FTIR spectra of premixed
\ce{H2O} + \ce{H2CO} ice at 10, 30, 70,
90, and 120 K.

\par\noindent
\textit{Electronic file:}
\texttt{\detokenize{Table_S04_H2O_H2CO_premixed_FTIR.csv}}
\par\medskip


\refstepcounter{table}
\label{tab:app_H2O_D2CO_layers}

\noindent
\textbf{Table \thetable.}
Baseline-corrected FTIR spectra of layered
\ce{H2O}/\ce{D2CO} ice at 10, 30, 60,
80, and 110 K.

\par\noindent
\textit{Electronic file:}
\texttt{\detokenize{Table_S05_H2O_D2CO_layered_FTIR.csv}}
\par\medskip


\refstepcounter{table}
\label{tab:app_H2O_D2CO_premix}

\noindent
\textbf{Table \thetable.}
Baseline-corrected FTIR spectra of premixed
\ce{H2O} + \ce{D2CO} ice at 10, 30, 60,
80, and 110 K.

\par\noindent
\textit{Electronic file:}
\texttt{\detokenize{Table_S06_H2O_D2CO_premixed_FTIR.csv}}
\par\medskip


\refstepcounter{table}
\label{tab:app_CO_D2CO_premix}

\noindent
\textbf{Table \thetable.}
Baseline-corrected FTIR spectra of premixed
CO + \ce{D2CO} ice at 10, 30, 60, 80,
and 110 K.

\par\noindent
\textit{Electronic file:}
\texttt{\detokenize{Table_S07_CO_D2CO_premixed_FTIR.csv}}
\par\medskip


\refstepcounter{table}
\label{tab:app_CO_D2CO_layers}

\noindent
\textbf{Table \thetable.}
Baseline-corrected FTIR spectra of layered
\ce{D2CO}/CO ice at 10, 30, 60, 80,
and 110 K.

\par\noindent
\textit{Electronic file:}
\texttt{\detokenize{Table_S08_D2CO_CO_layered_FTIR.csv}}
\par\medskip


\refstepcounter{table}
\label{tab:app_CO_H2O_D2CO}

\noindent
\textbf{Table \thetable.}
Baseline-corrected FTIR spectra of premixed
CO + \ce{H2O} + \ce{D2CO} ice at 10,
30, 60, 80, and 110 K.

\par\noindent
\textit{Electronic file:}
\texttt{\detokenize{Table_S09_CO_H2O_D2CO_premixed_FTIR.csv}}
\par\medskip


\refstepcounter{table}
\label{tab:app_CO2_CO_D2CO_layers}

\noindent
\textbf{Table \thetable.}
Baseline-corrected FTIR spectra of layered
\ce{CO2}/CO/\ce{D2CO} ice at 10, 30,
60, 80, and 110 K.

\par\noindent
\textit{Electronic file:}
\texttt{\detokenize{Table_S10_CO2_CO_D2CO_layered_FTIR.csv}}
\par\medskip


\refstepcounter{table}
\label{tab:app_CO_D2CO_CO2}

\noindent
\textbf{Table \thetable.}
Baseline-corrected FTIR spectra of premixed
CO + \ce{D2CO} + \ce{CO2} ice at 10,
30, 60, 80, and 110 K.

\par\noindent
\textit{Electronic file:}
\texttt{\detokenize{Table_S11_CO_CO2_D2CO_premixed_FTIR.csv}}
\par\medskip


\refstepcounter{table}
\label{tab:app_CO2_D2CO_H2O_layers}

\noindent
\textbf{Table \thetable.}
Baseline-corrected FTIR spectra of layered
\ce{CO2}/\ce{D2CO}/\ce{H2O} ice at 10,
30, 60, 80, and 110 K.

\par\noindent
\textit{Electronic file:}
\texttt{\detokenize{Table_S12_CO2_D2CO_H2O_layered_FTIR.csv}}
\par\medskip


\refstepcounter{table}
\label{tab:app_CO2_D2CO_H2O_premix}

\noindent
\textbf{Table \thetable.}
Baseline-corrected FTIR spectra of premixed
\ce{CO2} + \ce{D2CO} + \ce{H2O} ice
at 10, 30, 60, 80, and 110 K.

\par\noindent
\textit{Electronic file:}
\texttt{\detokenize{Table_S13_CO2_H2O_D2CO_premixed_FTIR.csv}}
\par\medskip

\end{appendix}

\end{document}